\documentclass[english,11pt]{article}
\usepackage[T1]{fontenc}
\usepackage[latin9]{inputenc}
\usepackage{amsmath}
\usepackage{amsthm, amsfonts}
\usepackage{fullpage}
\usepackage[margin=1in]{geometry}
\usepackage{amssymb}
\usepackage{eucal}
\usepackage{graphicx}
\usepackage{subcaption}
\usepackage{braket}
\usepackage{enumitem}
\usepackage{bm}
\usepackage{thmtools,thm-restate}
\usepackage{xcolor}
\usepackage{tikz}
\usepackage[bookmarks=false,hypertexnames=false]{hyperref}
\usepackage[ruled,vlined,linesnumbered]{algorithm2e}
\usepackage[capitalise,nameinlink]{cleveref}
\usepackage[font=footnotesize]{caption}
\usepackage[T1]{fontenc}
\usepackage{lmodern}
\usepackage{algorithmic}
\usepackage[most]{tcolorbox}
\usepackage{babel}
\usepackage{color}
\usepackage{etoolbox}
\makeatletter
\renewcommand\paragraph{\@startsection{paragraph}{4}{\z@}%
  {2ex \@plus .5ex \@minus .2ex}%
  {-0.6em}%
  {\normalfont\normalsize\bfseries}}
\makeatother

\AtBeginEnvironment{proof}{\renewcommand{\qedsymbol}{\defaultqedsymbol}}
\newenvironment{proofof}[2][Proof of]
  {\begin{proof}[\normalfont\bfseries #1 #2]\renewcommand{\qedsymbol}{\normalfont\small End of #2~\openbox}%
   \let\qedhere\relax}
  {\end{proof}}

\DeclareRobustCommand{\stepnum}[1]{\tikz[baseline=(n.base)]\node[circle,draw,inner sep=1pt,font=\scriptsize](n){#1};}

\newcommand{\Inf}{\mathrm{Inf}}

\newcommand{\poly}{\mathrm{poly}}

\newcommand{\eps}{\varepsilon}
\providecommand{\lemmaname}{Lemma}
\providecommand{\remarkname}{Remark}
\providecommand{\theoremname}{Theorem}

\newcommand{\R}{{\mathbb R}}

\newcommand{\pmone}{\{\pm 1\}}

\newcommand{\E}{\mathbb{E}}

\newcommand{\beq}{\begin{equation}}
\newcommand{\eeq}{\end{equation}}

\newcommand{\bD}{\bm{D}}
\newcommand{\bR}{\bm{R}}

\newcommand{\ind}{\mathbf{1}}

\renewcommand{\phi}{\varphi}

\newcommand{\pmones}{\{\pm 1\}^n}

\newcommand{\bX}{\boldsymbol{X}}
\newcommand{\bY}{\boldsymbol{Y}}
\newcommand{\bZ}{\boldsymbol{Z}}
\newcommand{\bU}{\boldsymbol{U}}
\newcommand{\bV}{\boldsymbol{V}}

\renewcommand{\emptyset}{\varnothing}
\newcommand{\intr}{\operatorname{int}}

\newcommand{\face}[2]{C(#1,{#2})}

\newcommand{\ansbox}[1]{%
  \makebox[2.8em][c]{\fbox{\makebox[1.8em][l]{\strut #1}}}%
}
\newcommand{\yes}{\ansbox{Yes}}
\newcommand{\no}{\ansbox{No}}

\newif\ifshowcomments
\showcommentstrue
\ifshowcomments
\newcommand{\shachar}[1]{{\color{blue} (Shachar: #1)}}
\newcommand{\makrand}[1]{{\color{darkgreen} (Makrand: #1)}}
\newcommand{\nikhil}[1]{{\color{red} (Nikhil: #1)}}
\else
  \newcommand{\shachar}[1]{}
\newcommand{\makrand}[1]{}
\newcommand{\nikhil}[1]{}
\fi

\usetikzlibrary{quantikz}
\definecolor{darkgreen}{rgb}{0,0.5,0}
\definecolor{illiniblue}{HTML}{13294B}
\definecolor{industrialblue}{HTML}{1D58A7}
\definecolor{illiniorange}{HTML}{FF5F05}
\definecolor{illiniorangedark}{HTML}{C84113}
\hypersetup{colorlinks=true, linkcolor=industrialblue, citecolor=illiniorange}
\usetikzlibrary{arrows.meta,calc}
\definecolor{illiniblue}{HTML}{13294B}
\definecolor{illiniorange}{HTML}{FF5F05}
\definecolor{storm}{HTML}{707372}
\tikzset{
  v/.style={circle,fill=black,inner sep=1.4pt},
  match/.style={storm,thick,-{Stealth[length=2mm]}},
  old/.style={storm!50,thick},
  new/.style={illiniblue,line width=1.5pt},
  hL/.style={illiniblue,thick,-{Stealth[length=2mm]}},
  hR/.style={illiniorange,thick,-{Stealth[length=2mm]}},
  hLnew/.style={illiniblue,line width=1.5pt,-{Stealth[length=2.3mm]}},
  faintL/.style={illiniblue!35,thick,-{Stealth[length=2mm]}},
  faintR/.style={illiniorange!35,thick,-{Stealth[length=2mm]}},
  seeL/.style={illiniblue,thick,dashed,-{Stealth[length=2mm]}},
  seeR/.style={illiniorange,thick,dashed,-{Stealth[length=2mm]}},
  rhoold/.style={storm!55,thick,dashed,-{Stealth[length=2mm]}},
  lb/.style={font=\footnotesize},
}
\counterwithin{figure}{section}
\newtheoremstyle{plainbi}{12pt plus 4pt minus 2pt}{12pt plus 4pt minus 2pt}{\itshape}{}{\bfseries}{.}{5pt plus 1pt minus 1pt}%
  {\thmname{#1}\thmnumber{ #2}\thmnote{ (\textit{#3})}}
\theoremstyle{plainbi}
\newtheorem{theorem}{Theorem}[section]
\newtheorem{claim}[theorem]{Claim}
\newtheorem{proposition}[theorem]{Proposition}
\newtheorem{lemma}[theorem]{Lemma}
\newtheorem{corollary}[theorem]{Corollary}

\newtheorem{definition}[theorem]{Definition}
\makeatletter
\theoremstyle{plain}

\theoremstyle{plain}

\theoremstyle{remark}

\numberwithin{equation}{section}
\tcbset{mainthm/.style={enhanced, colback=gray!6, colframe=black,
  boxrule=0.5pt, arc=2pt, left=8pt, right=8pt, top=2pt, bottom=4pt,
  before skip=10pt, after skip=10pt}}
\makeatother
\date{} 
\allowdisplaybreaks
\begin{document}

\title{An Average-Case Talagrand Inequality \\
with Applications to Quantum Speedups}
\author{ Nikhil Bansal\thanks{\texttt{bansaln@umich.edu}.}\\ \small University of Michigan \and
 Shachar Lovett\thanks{\texttt{lovett@ucsd.edu}. }\\ \small{UC San Diego}
 \and
 Makrand Sinha\thanks{\texttt{msinha@illinois.edu}.}\\ \small University of Illinois Urbana-Champaign 
}

\maketitle

\begin{abstract}
Talagrand's convex distance inequality gives sharp concentration on the Boolean hypercube in terms of local Euclidean certificates. We prove a generalization in terms of averaged certificates, which applies when a function is sensitive to a coordinate at a few points but not on average. Our proof extends Marton's optimal transport approach to Talagrand's inequality, which works with couplings of probability distributions. We construct a new coupling that satisfies a global constraint using a quantitative analogue of Reimer's Butterfly lemma that was recently discovered by an LLM-based research system (\href{https://arxiv.org/abs/2611.09773}{arXiv:2611.09773}). As an application, bounded functions with fractional certificate complexity $K$ can be $\eps$-approximated by decision trees of depth $\poly(K,\frac{1}{\eps},\log\frac{1}{\delta})$ on all but a $\delta$ fraction of the inputs. This proves a strong form of a conjecture of Aaronson and Ambainis, with consequences for quantum speedups and BPP vs.\ BQP.
\end{abstract}

\thispagestyle{empty}
\clearpage
\newpage
\setcounter{page}{1}

\allowdisplaybreaks

\section{Introduction}

Talagrand's convex distance inequality~\cite{Talagrand95} is one of the most powerful tools for proving concentration on product spaces, with applications in combinatorial optimization~\cite{Steele97}, graph colouring~\cite{MolloyReed02}, random matrix theory~\cite{AKV02} and the analysis of randomized algorithms~\cite{DubhashiPanconesi09}. On the Boolean hypercube its most useful form (see \cite{Lugosi}) is stated in terms of \emph{certificates}. Let $f\colon\pmones\to\R$ and suppose that every $x\in\pmones$ has a vector $\theta(x)\in\R^n_{\ge0}$ with $\|\theta(x)\|_2\le L$ such that
\begin{equation}\label{eq:onesided-Tal}
  f(x)-f(y)\le\sum_{i=1}^n\theta_i(x)\,\bm{1}[x_i\neq y_i]
  \qquad\text{for all } y \in \pmones.
\end{equation}
Then for uniform $\bX\in\pmones$, we have $\Pr\bigl[|f(\bX)-\mathrm{med}(f)|\ge t\bigr]\le 2\exp(-ct^2/L^2)$.\footnote{Under \cref{eq:onesided-Tal} alone, the lower tail already satisfies the bound with the average $\E[\|\theta(\bX)\|_2^2]$ in place of $L^2$, while the upper tail in general does not.} In applications where one can assume the two-sided condition
\begin{equation}\label{eq:twosided-Tal}
  |f(x)-f(y)|\le\sum_{i=1}^n\theta_i(x)\,\bm{1}[x_i\neq y_i]
  \qquad\text{for all } y  \in \pmones,
\end{equation}
the worst case $L^2$ can be replaced by the average $\E[\|\theta(\bX)\|_2^2]$, so that $\Pr\bigl[|f(\bX)-\mathrm{med}(f)|\ge t\bigr]\le 2\exp(-ct^2/\E[\|\theta(\bX)\|_2^2])$.

Both bounds are governed by the norm of the \emph{local} certificate $\theta(x)$, in the worst case or on average. In many situations, however, the correct scale of the fluctuations seems to be determined by \emph{global} behavior, such as the norm $\|\E[\theta(\bX)]\|_2$ of the \emph{averaged certificate}. This can be much smaller than $\E[\|\theta(\bX)\|_2^2]^{1/2}$ when each certificate is concentrated on a few coordinates but these coordinates move around with $x$. For instance, if $\theta(x)=e_{i(x)}$ is a standard basis vector whose coordinate $i(x)$ is uniformly distributed over $[n]$, then $\E[\|\theta(\bX)\|_2^2]=1$ while $\|\E[\theta(\bX)]\|_2^2=1/n$. So a bound in terms of the averaged certificate would be of the form $\exp(-cnt^2)$ rather than $\exp(-ct^2)$. Simply replacing $\E[\|\theta(\bX)\|_2^2]$ by $\|\E[\theta(\bX)]\|_2^2$ is not possible, as an example in \Cref{sec:optimality} shows. One can nevertheless hope for a bound in terms of the averaged certificate with a correction term and this is what we prove.

\paragraph{Concentration from Averaged Certificates.} We prove a generalization of Talagrand's inequality that gives concentration at the scale determined by the averaged certificate.
\begin{tcolorbox}[mainthm]
\begin{theorem}[Concentration from Averaged Certificates]\label{thm:tail}
Let $f\colon\pmones\to\R$ have certificates $\theta\colon\pmones\to\R^n_{\ge 0}$ satisfying \eqref{eq:twosided-Tal} with $\|\theta(x)\|_1\le K$ for every $x$. Then for every $t>0$,
\[
\Pr_{\bX \in \pmones}\bigl[|f(\bX)-\mathrm{med}(f)|\ge t\bigr]\ \le\ 2\exp\Bigl(-\frac{c\,t^{2}}{V(t)}\Bigr),
\]
where $V(t)=\sum_{i=1}^n\min\bigl\{\E[\theta_i(\bX)^2],\ \frac{K}{t}\,(\E[\theta_i(\bX)])^2\bigr\}$, $c>0$ is an absolute constant and $\mathrm{med}(f)$ is the median of $f$.
\end{theorem}
\end{tcolorbox}

Since $V(t)\le\min\{\E[\|\theta(\bX)\|_2^2],\ \frac Kt\|\E[\theta(\bX)]\|_2^2\}$, \cref{thm:tail} recovers the two-sided Talagrand bound up to constants. It also gives the bound $\exp(-ct^3/(K\|{\E\theta(\bX)}\|_2^2))$, which depends on the certificates only through their average. For instance, when $K=1$ and $\|{\E[\theta(\bX)]}\|_2^2=1/n$, it gives $\exp(-cnt^3)$, so $f$ fluctuates at scale at most $n^{-1/3}$ rather than the scale $1$ given by Talagrand's inequality. Moreover, since the minimum in $V(t)$ is taken coordinate by coordinate, $V(t)$ can be lower than both $\E[\|\theta(\bX)\|_2^2]$ and $\frac Kt\|\E[\theta(\bX)]\|_2^2$.

Both the factor $K/t$ in $V(t)$ and the two-sided condition are needed, as \Cref{sec:optimality} shows. First, the factor $K/t$ cannot be replaced by $(K/t)^a$ for any $a<1$. Second, no bound in terms of the averaged certificate is possible under the one-sided condition~\cref{eq:onesided-Tal}.

Finally, just as Talagrand's inequality has a dual formulation in terms of the Euclidean distance from a point of the Boolean cube to the convex hull of a set, \cref{thm:tail} admits a dual formulation in terms of optimal transport. It is less natural than the certificate form and we do not discuss it.

\paragraph{Techniques.} These variants of Talagrand's inequality for averaged certificates rely on a recent quantitative analogue of Reimer's Butterfly lemma~\cite{Rei}, which was discovered by an LLM-based research system developed by Turturean~\cite{Tur} and is explained in the nice accompanying exposition by Blanc, Docter, Strassle and Tan~\cite{AAexposition}. We highlight it as a new technique for bounding optimal transport costs under global constraints. We believe it can help develop a systematic understanding of concentration governed by the global behavior of certificates, towards which this paper takes initial steps.

\subsection{Applications to Bounded Polynomials and Quantum Speedups}\label{sec:apps}

In this section, we note some interesting consequences of the prior concentration inequality to bounded polynomials and quantum query algorithms. 

\paragraph{High Confidence Decision Trees from Certificates.} As a first application we show that any function that has two-sided certificates of small $\ell_1$-cost can be approximated with a decision tree with high confidence. Below, we write $f_\rho$ to denote the restriction of the function $f$ to where the coordinates read on the path to a leaf $\rho$ are fixed to the corresponding values.

\begin{theorem}[High confidence decision tree]\label{thm:sim}
    Let $0<\eps$ and $0< \delta <1$ and let $f:\pmones \to \R$ be a function that has certificates $\theta: \pmones \to \R^n_{\ge 0}$ satisfying \cref{eq:twosided-Tal} of cost $\|\theta(x)\|_1\le K$ for every $x \in \pmones$. Then, there is a decision tree $T: \pmones \to \R$ of depth $O({K^3}{\eps^{-3}} \log^2 (2/\delta))$ that outputs the median $\mathrm{med}(f_{\rho})$ at each leaf $\rho$ and satisfies $\Pr_{\bX \in \pmones}[|f(\bX)-T(\bX)|> \eps] \le \delta$.
\end{theorem}

The construction of the decision tree in \cref{thm:sim} can also be adapted to other tasks. For example, let $\nu$ be a distribution on $\pmones$ whose density $f(x)=\nu(x)/\mu(x)$ with respect to the uniform measure $\mu$ on $\pmones$ has certificates of $\ell_1$-cost $K$ satisfying \cref{eq:twosided-Tal}. Then $\nu$ is $\eps$-close in total variation distance to a mixture of uniform distributions on subcubes, namely the sets of inputs reaching the leaves of a decision tree of depth $\poly(K,1/\eps)$.

\paragraph{Strong Forms of a Conjecture of Aaronson and Ambainis.}  There are also some interesting consequences of the above high-confidence result for bounded polynomials and quantum speedups. It is well known~\cite{Tal13,ABDK21,LZ22,ABD26} that a polynomial $f\colon\pmones\to[0,1]$ of degree $d$ has certificates\footnote{In query complexity, certificates of $\ell_1$-cost $K$ are called fractional certificates of complexity $K$.} of $\ell_1$-cost $K=O(d^2)$. So \cref{thm:sim} approximates $f$ on all but a $\delta$ fraction of the inputs by a decision tree of depth $O(d^6\eps^{-3}\log^2(2/\delta))$. Approximations of this kind are the subject of a conjecture of Aaronson and Ambainis~\cite{AA14}, which asks for depth $\poly(d,1/\eps,1/\delta)$. For Boolean-valued functions the conjecture follows from~\cite{Nis91,NS94,Mid04}. After a long line of work on special cases and variants~\cite{DFKO07,Mon12,OZ16,ABP19,DMP19,BSdW22,LZ22,Esc24,Bha25,GMNR26,LM26,ESP26}, an LLM-developed proof~\cite{Tur} recently settled the conjecture (see also \cite{AAexposition,HMP26}). Our bound gives a strong form of this conjecture, with $\poly{\log}(1/\delta)$ in place of $\poly(1/\delta)$.

The conjecture matters for quantum speedups, since the acceptance probability of a quantum algorithm that makes $q$ queries is a polynomial of degree at most $2q$ with values in $[0,1]$~\cite{BBCMW01}. Taking $d=2q$ gives the following simulation of quantum algorithms by decision trees.

\begin{corollary}[Strong classical simulation of quantum algorithms]\label{thm:aa}
 Let $0<\varepsilon,\delta<1$ and let $p:\pmones \to[0,1]$ be the acceptance probability of a quantum algorithm that makes $q$ queries. Then, there is a deterministic decision tree $T$ of depth $O\bigl(q^6\varepsilon^{-3}\log^2(2/\delta)\bigr)$ such that $\Pr_{\bX \in \pmones}\bigl[|p(\bX)-T(\bX)|>\varepsilon\bigr]\le\delta$.
\end{corollary}

Thus, exponential quantum speedups are impossible under the uniform distribution. Because the dependence on $\delta$ is polylogarithmic, the same conclusion holds for every distribution that is not too far from uniform.

\begin{corollary}[High-entropy distributions]\label{cor:entropy}
Let $p,q,\eps,\delta$ be as in \cref{thm:aa}, let $k\ge0$ and let $\nu$ be a distribution on $\pmones$.
\begin{enumerate}[label=(\alph*)]
\item If $\nu$ has min-entropy $H_\infty(\nu)\ge n-k$, there is a decision tree $T$ of depth $O\bigl(q^6\eps^{-3}(k+\log(2/\delta))^2\bigr)$ with $\Pr_{\bX\sim\nu}[|p(\bX)-T(\bX)|>\eps]\le\delta$.
\item If $\nu$ has Shannon entropy $H(\nu)\ge n-k$, there is a decision tree $T$ of depth $O\bigl(q^6\eps^{-3}(k+1)^2\delta^{-2}\bigr)$ with the same guarantee.
\end{enumerate}
\end{corollary}

Part~(a) has applications  in quantum cryptography~\cite{Liu}. In part~(b) the dependence on $\delta$ cannot be made polylogarithmic.\footnote{Let $\nu$ sample from the Forrelation distribution~\cite{AA:forrelation} with probability $\frac1n$ and from the uniform distribution otherwise, so that $k\le1$. Since Forrelation has a quantum algorithm with one query, taking $\eps\asymp1$ and $\delta=\frac1{4n}$, a polylogarithmic dependence on $\delta$ would give a classical algorithm for Forrelation with $\poly{\log}(n)$ queries, while $n^{\Omega(1)}$ queries are needed.} Such concentration inequalities may also have applications to search problems in quantum query complexity, which we leave for future work.

\paragraph{BPP vs BQP.} Blanc, Docter, Strassle and Tan~\cite{LiYang} showed that a variant of \cref{thm:aa} with polylogarithmic dependence on $\delta$ would have consequences for the $\mathsf{BPP}$ versus $\mathsf{BQP}$ question. We verify their hypothesis in \cref{sec:appendix} and obtain the following.

\begin{corollary}\label{thm:bpp}
    $\mathrm{PromiseBPP}= \mathrm{PromiseBQP} \iff  \mathrm{PromiseBPP^O}= \mathrm{PromiseBQP^O}$ holds with probability $1$ for a uniformly random oracle $O$.
\end{corollary}

\subsection{Overview of Key Ideas}

\paragraph{Marton's Optimal Transport Proof.} Our starting point for \cref{thm:tail} is the optimal transport proof of Talagrand's inequality due to Marton~\cite{Marton96}. It couples a uniformly random $\bU\in\pmones$ with a point $\bV$ that is uniform on the tail $S=\{f\le\E[f(\bU)]-t\}$, that is, it constructs a joint distribution of $(\bU,\bV)$ whose marginals are uniform on $\pmones$ and on $S$. Since $\bU$ is uniform and $f(\bV)\le\E[f(\bU)]-t$, we have $\E_{\bU,\bV}[f(\bU)-f(\bV)]\ge t$. On the other hand, using the certificates, $\E_{\bU,\bV}[f(\bU)-f(\bV)]$ is at most the expected sum of $\theta_i(\bU)$ over the coordinates $i$ on which $\bU$ and $\bV$ differ. Marton builds the coupling greedily one coordinate at a time so that, given $\bU$, each coordinate changes with small probability. Marton's analysis of this coupling (see \cref{lem:marton}) gives
\[
t\le\E_{\bU,\bV}[f(\bU)-f(\bV)]\le\sqrt{\E\big[\|\theta(\bU)\|^2\big]\ln(1/\Pr[\bU\in S])},
\]
that is, $\Pr[\bU\in S]\le\exp(-t^2/\E[\|\theta(\bU)\|^2])$. The upper tail is obtained similarly if one assumes the two-sided condition \eqref{eq:twosided-Tal}.

\paragraph{Beyond Marton's Coupling.} If $\theta(x)$ were the same for every $x \in \pmones$, the bound above would be $\exp(-t^2/\|\E[\theta(\bX)]\|^2)$. This is too good
to be true in general: our bound $\exp(-t^3/(K\|\E[\theta(\bX)]\|^2))$ is weaker by a factor $t/K$ in the exponent and \Cref{sec:optimality} shows that this loss is necessary. The difficulty is that $\theta_i(x)$ is large at some points and small at others. Changing coordinate $i$ at $\bU$ lowers $f$ by at most $\theta_i(\bU)$, so if the coupling changes $i$ where $\theta_i$ is large, Marton's bound picks up these large values and depends on $\E[\|\theta(\bU)\|^2]$. A bound in terms of $\E[\theta_i(\bX)]$ needs a coupling that keeps coordinate $i$ fixed wherever $\theta_i(x)$ is much larger than $\E[\theta_i(\bX)]$. Since these points depend on the whole function $\theta_i$, this is a global constraint that Marton's greedy coupling cannot enforce.

Our main tool is a new coupling that enforces this constraint (\cref{lem:frozen}). It relies on a recent quantitative analogue of Reimer's Butterfly lemma~\cite{Rei}, which was discovered by an LLM-based research system developed by Turturean~\cite{Tur}. Like Marton's coupling, it moves a uniform point $\bU$ to a point $\bV$ of a set $A\subseteq\pmones$, such as a tail of $f$. In addition, it freezes a prescribed set of coordinates of $\bU$, which is allowed to depend on the point $\bU$. The resulting proof is less direct than Marton's, since the new coupling bounds how often coordinate $i$ changes by the size of the boundary of $A$ in direction $i$, rather than by the measure of $A$. So instead of coupling directly with the tail as Marton does, we compare the tails at nearby thresholds and iterate.

\paragraph{Decision Trees for Bounded Polynomials.} Our main application is to approximating bounded polynomials, such as the acceptance probabilities of quantum query algorithms, by decision trees. Whether every bounded low-degree polynomial can be approximated on most inputs by a shallow decision tree is the subject of a conjecture of Aaronson and Ambainis~\cite{AA14}. It is usually approached through influences, which measure how much flipping a single variable changes the polynomial on average. One shows that every such polynomial has an influential variable and then builds the tree by repeatedly querying such variables. 

Certificates give a more direct route to build a decision tree. The tree of \cref{thm:sim} queries a coordinate $i$ whenever its average weight $\E[\theta_i(\bX)]$ is large, where $\bX$ is uniform on the current subcube. So at a leaf every unqueried coordinate has average weight at most some small $\gamma$. Since $\|\theta(x)\|_1\le K$, the averaged certificate then has small $\ell_2$ norm, namely $\|\E[\theta(\bX)]\|_2^2\le\gamma\|\E[\theta(\bX)]\|_1\le\gamma K$. The certificates at individual points can still be large, so neither Talagrand's inequality nor any other previously known approach shows that $f$ deviates from its median on the leaf only at the small scale set by the averaged certificate. Showing this from the averaged certificate alone is the crux of the conjecture of Aaronson and Ambainis. This is exactly what our concentration inequality (\cref{thm:tail}) does.

\subsection{Acknowledgments} We are indebted to Ronald de Wolf, who preferred not to be listed as a co-author, for many ongoing weekly discussions on this topic since 2020 from which much of this research was shaped. NB is supported by NSF award CCF-2504995. SL is supported by a Simons Investigator Award \#929894 and NSF award CCF-2425349. MS acknowledges support from the NSF award QCIS-FF: Quantum Computing \& Information Science Faculty Fellow at the University of Illinois Urbana-Champaign (NSF 1955032) and from an IBM-Illinois Discovery Accelerator Institute (IIDAI) research grant. Parts of this work were done during visits to the Simons Institute for the Theory of Computing over the past several years.

\section{Preliminaries}\label{sec:prelim}

\paragraph{Notation.} We write random variables in bold, such as $\bX$ and $\bD$, and their values in plain letters, such as $x$ and $D$. For a set $S$, we write $\E_{\bX\in S}$ and $\Pr_{\bX\in S}$ for the expectation and probability over $\bX$ uniform on $S$, and for a distribution $\mu$, we write $\bX\sim\mu$ to denote that $\bX$ has distribution $\mu$. For $x\in\pmones$ and $S\subseteq[n]$, $x_S\in\pmone^S$ denotes the restriction of $x$ to coordinates in $S$ and $x^{(S)}$ denotes $x$ with the coordinates in $S$ flipped. We also use the shorthand $x^{(i)}\coloneqq x^{(\{i\})}$. The subcube of points that agree with $x$ outside $S$ is $\face{x}{S} \coloneqq \{(y,x_{S^c})\mid y\in\pmone^S\}$. The boundary of a set $A \subseteq \pmones$ in direction $i \in [n]$ is $\partial_iA\coloneqq\{x\in A\mid x^{(i)}\notin A\}$, and the influence of $i$ on $A$ is $\Inf_i(A)\coloneqq\Pr[\ind_A(\bX)\ne\ind_A(\bX^{(i)})]=2|\partial_iA|/2^n$. We write $a_+\coloneqq\max\{a,0\}$.

\paragraph{$H$-interior of Sets.} 
This definition is non-standard and will play a key role in our proofs.
For a subset $A\subseteq\pmones$ and a subset of coordinates $H\subseteq[n]$, the \emph{$H$-interior} of $A$ is the set of points that stay in $A$ however their coordinates in $H$ are changed,
\[
\intr_H(A) \coloneqq \{x\in\pmones\mid \face{x}{H}\subseteq A\}.
\]
Since $x\in\face{x}{H}$, we have $\intr_H(A)\subseteq A$. For $H=\emptyset$ the subcube $\face{x}{H}$ is just $\{x\}$, so $\intr_\emptyset(A)=A$. Moreover $\intr_H(A)\subseteq\intr_{H'}(A)$ whenever $H'\subseteq H$ and $\intr_{[n]}(A)$ is empty unless $A$ is the whole cube. Intuitively, one can think of $\face{x}{H}$ as a neighbourhood of $x$ in the directions of $H$, so that $\intr_H(A)$ is like the interior of $A$ in topology. The neighbourhood grows with $H$, so the interior shrinks.

\paragraph{Decision Tree and Restrictions.} A \emph{decision tree} $T$ is a rooted binary tree whose internal nodes are labeled by coordinates $i \in [n]$ and whose leaves are labeled by outputs, such as real numbers. On input $x\in\{\pm1\}^n$, we start at the root and when we reach a node labeled $i$, we query the value of the bit $x_i$.  We go to the left child if $x_i=-1$ and to the right child if $x_i=1$. The output of the tree $T(x)$ is the label of the leaf reached. For a node $\rho$, let $C_\rho \subseteq \pmones$ be the subcube of inputs that reach $\rho$, that is, those that agree with the values read on the path to $\rho$.  We write $f_\rho: C_\rho\to\R$ to denote the restriction of the function $f$ to the subcube $C_\rho$, i.e. $f_\rho(x)=f(x)$ where the coordinates read on the path to $\rho$ are fixed to the corresponding values. 

\paragraph{Quantum Query Algorithms.} Fix a finite-dimensional Hilbert space $H$ with an orthogonal decomposition $H=H_0\oplus H_1\oplus\dots\oplus H_n$ (the $H_i$ may have any dimension, which accounts for the workspace), and let $P_i$ be the orthogonal projection onto $H_i$. For $x\in\pmones$, the \emph{oracle} $O_x$ is the unitary that acts on $H_i$ as multiplication by $x_i$ for $i\in[n]$ and as the identity on $H_0$. A \emph{$q$-query quantum algorithm} is given by a unit vector $\psi_0\in H$, unitaries $U_0,\dots,U_q$ on $H$ and an orthogonal projection $\Pi$ on $H$. On input $x$, let
\[
\psi_t(x)=U_{t-1}O_x\cdots U_1O_xU_0\psi_0\qquad t\in[q]
\]
be the state just before the $t$-th query. The acceptance probability of the algorithm is $p(x)=\|\Pi U_qO_x\psi_q(x)\|^2$, which is a polynomial of degree at most $2q$ that takes values in $[0,1]$ on $\pmones$.

\subsection{Couplings and Optimal Transport}

\paragraph{Couplings.} A \emph{coupling} of random variables $\bU$ and $\bV$ is a joint distribution of $(\bU,\bV)$ whose marginals are the distributions of $\bU$ and $\bV$. Under a coupling, $\E_{\bU,\bV}$ is the expectation over the pair and $\Pr_{\bV}[\cdot\mid\bU]$ is the probability over $\bV$ given $\bU$.

\paragraph{Marton's Coupling.} We need the following lemma which is the coupling form of Talagrand's inequality, due to
Marton~\cite{Marton96}.

\begin{lemma}[Marton's Coupling]\label{lem:marton}
Let $\bU$ be uniform on $\{\pm1\}^m$ and $\bV$ be uniform on a non-empty $S\subseteq\{\pm1\}^m$. There is
a coupling of $\bU$ with $\bV$ such that,
\[
 \frac14\E_{\bU}\big[\|\bU-\E[\bV\mid\bU]\|_2^2\big] = \sum_{i=1}^m\E_{\bU}\left(\Pr_{\bV}[\bU_i\ne \bV_i\mid \bU]^2\right)\le\ln\left(\frac1{\Pr[\bU\in S]}\right).
\]
\end{lemma}

To see why it implies Talagrand's inequality: if $f$ has (one-sided) certificates $\theta$ as in \cref{eq:onesided-Tal}, then by Cauchy-Schwarz and the lemma,
\[
  \E_{\bU,\bV}\big[f(\bU)-f(\bV)\big]\le\E_{\bU}\left[\sum_i\theta_i(\bU)\Pr_{\bV}[\bU_i\ne \bV_i\mid \bU]\right]
  \le\sqrt{\E_{\bU}\|\theta(\bU)\|^2\cdot\ln(1/\Pr[\bU\in S])}.
\]
Taking $S=\{x \mid f(x)\le\E_{\bU}f(\bU)-t\}$, the left hand side is at least $t$, so
$\Pr_{\bU}[f(\bU)\le\E_{\bU}f(\bU)-t]\le\exp\big(-t^2/\E\|\theta(\bU)\|^2\big)$, which is the lower
tail implied by Talagrand's inequality.

\paragraph{Coupling with frozen coordinates.}
The following lemma follows from a quantitative analogue of Reimer's Butterfly lemma (see \Cref{sec:frozen}), which was discovered by an LLM-based research system developed by Turturean~\cite{Tur} as part of a proof of the Aaronson-Ambainis conjecture. This is one of the key tools that enable us to handle averaged certificates. To state the lemma, let us recall that $\intr_H(A)=\{x\in\pmones\mid \face{x}{H} \subseteq A\}$ is the set of points that stay in $A$ however their coordinates in $H$ are changed and let us write $\mu$ to denote the uniform measure on $\pmones$. We say the $H$-interior of $A$ is \emph{$\gamma$-heavy} if $\mu(\intr_H(A))\ge\gamma$, that is, if at least a $\gamma$ fraction of the points of the cube stay in $A$ however their coordinates in $H$ are changed.

\begin{restatable}[Coupling with frozen coordinates]{lemma}{frozenlemma}\label{lem:frozen}
Let $A\subseteq\pmones$, $\gamma>0$ and for each $y\in\pmones$ let $H(y)\subseteq[n]$ be a set of coordinates such that the $H(y)$-interior of $A$ is $\gamma$-heavy. Then, there is a coupling $(\bY,\bY')$ with $\bY$ uniform on the cube $\pmones$ and $\bY'\in A$ such that
\begin{enumerate}[label=(\roman*)]
\item (Frozen coordinates do not flip) $\bY'_i=\bY_i$ for all $i\in H(\bY)$.
\item (Bounded probability mass) $\gamma\cdot\Pr[\bY'=z]\le2^{-n}$ for every $z\in\pmones$.
\item (Bound on coordinate $i$ flips) $\gamma\cdot\Pr[\bY_i\ne\bY'_i]\le\frac14\Inf_i(A)$ for every $i\in[n]$.
\end{enumerate}
\end{restatable}

If $H(y)=\emptyset$ for every $y$, Marton's coupling already gives these guarantees. But even when each $H(y)$ is a single coordinate that depends on $y$, property~(i) is a global constraint, which a greedy coupling such as Marton's cannot enforce.

For completeness, we include a proof of \cref{lem:frozen} in \Cref{sec:frozen}, assuming the quantitative Butterfly lemma.

\section{Proof of the Concentration Inequality\texorpdfstring{ (\Cref{thm:tail})}{}}

Throughout this section, $f$ and $\theta$ are as in \cref{thm:tail} and $\bX$ is uniform on $\pmones$. We first prove a weaker form of \cref{thm:tail}, in which $V(t)$ is replaced by its upper bound $\frac Kt\|\E[\theta(\bX)]\|_2^2$, obtained by taking the second term of the minimum for every coordinate. Its proof contains the main new ideas.

\begin{theorem}[Cubic bound]\label{thm:cubic}
There is an absolute constant $c>0$ such that for every $t>0$,
\[
\Pr\bigl[|f(\bX)-\mathrm{med}(f)|\ge t\bigr]\le2\exp\left(-\frac{ct^3}{K\|\E[\theta(\bX)]\|_2^2}\right).
\]
\end{theorem}

This will be proved in \Cref{sec:cubic}. Then, in \Cref{sec:tal}, we prove the general form of \Cref{thm:tail} by integrating this proof with Marton's coupling-based proof of Talagrand's inequality.

\subsection{The Cubic Bound}\label{sec:cubic}

We write $\alpha_i=\E[\theta_i(\bX)]$ and $\alpha(T)=\sum_{i\in T}\alpha_i$ for $T\subseteq[n]$. By translating $f$, we may assume that the median is $\mathrm{med}(f)=0$. It suffices to bound the upper tail, since the lower tail follows by applying the same bound to $-f$. Let $\kappa=K\|\alpha\|^2$.

The proof of \cref{thm:cubic} will require us to track the tails of all restrictions of $f$ in which some coordinates are set to maximize $f$. To present it in the most transparent way, we first prove it for functions where these tails are bounded by the tail of $f$ up to a shift. We call such functions stable and remove this assumption afterwards.

\begin{definition}[Stable Functions]\label{def:stable} For $T\subseteq [n]$, let $f_T(z)=\sup_{y\in\pmone^T}f(y,z)-8\alpha(T)$ is the \emph{shifted restriction} of $f$ on $T$.
We call $f$ \emph{stable} if $\Pr[f_T(\bX_{[n]\setminus T})\ge s]\le\Pr[f(\bX)\ge s]$ for every $T\subseteq[n]$ and $s\in\R$.
\end{definition}

That is, $f$ is stable when the heaviest tail among all shifted restrictions is attained at $T=\emptyset$. Note that changing the coordinates in $T$ changes $f(x)$ by at most $\sum_{j\in T}\theta_j(x)$, which is $\alpha(T)$ on average, so the shift $8\alpha(T)$ is a constant factor of the average change.

We will follow the iterative isoperimetric approach of~\cite{GM83}. We will compare the tail $P(s)=\Pr[f(\bX)\ge s]$ at two nearby thresholds $s'<s$ and show that $P(s)\le P(s')^{4/3}$. Applying this to an increasing sequence of thresholds, starting from the median, the tail decreases rapidly along the sequence, which gives the tail bound. Our key proposition is the following.

\begin{proposition}[Square-root drop]\label{prop:sqrt}
Let $h>0$ and $s\in\R$ with $e^{-h^3/(512\kappa)}\le P(s)\le\frac34$. Then
\[
  P(s-2h)\ge\sqrt{\tfrac78P(s)}\ge P(s)^{3/4}.
\]
\end{proposition}

We prove this proposition for stable $f$ in \Cref{sec:drop} and in general in \Cref{sec:unstable}. We now use it to prove \cref{thm:cubic} for stable $f$.

\begin{proofof}{\cref{thm:cubic} for stable $f$}
Let $u_0=t/2$. Since $u_0>0$ and $\mathrm{med}(f)=0$, we have $P(u_0)\le\frac12$. Let $q_j=(\frac34)^{(4/3)^j}$ and consider the thresholds $u_0<u_1<u_2<\cdots$ given by $u_{j+1}=u_j+2h_j$, where $e^{-h_j^3/(512\kappa)}=q_{j+1}$. Since $q_{j+1}=q_j^{4/3}$, the jumps grow geometrically, $h_{j+1}=(\frac43)^{1/3}h_j$. We have $P(u_j)\le q_j$ for every $j$. Indeed, $P(u_0)\le\frac12\le q_0$. And if $P(u_j)\le q_j$, then either $P(u_{j+1})<q_{j+1}$, or \cref{prop:sqrt} with $s=u_{j+1}$ and $h=h_j$ gives $P(u_{j+1})\le P(u_j)^{4/3}\le q_{j+1}$:
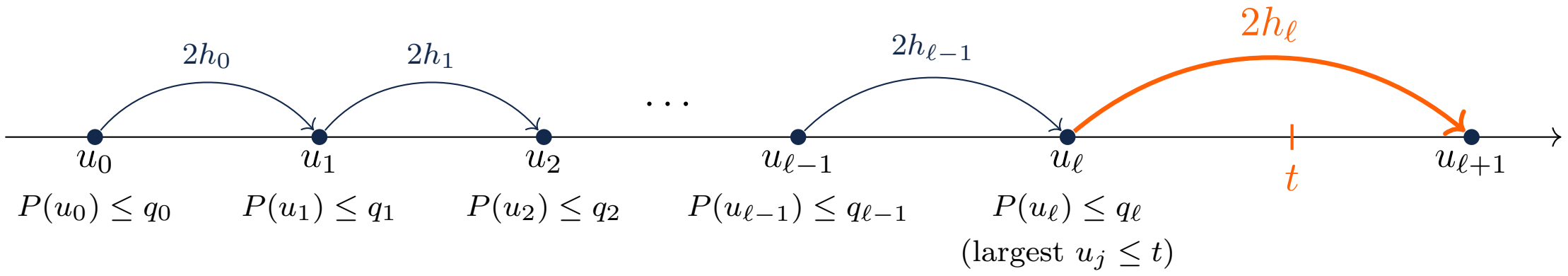
\begin{center}
\begin{tikzpicture}[x=1.4cm,y=1cm,pt/.style={circle,fill=illiniblue,inner sep=1.5pt},lab/.style={font=\scriptsize},ul/.style={below,align=center,inner sep=2pt,font=\small}]
\draw[thin,->] (0.2,0) -- (10.6,0);
\node[pt] (a0) at (0.8,0) {}; \node[ul] at (0.8,-0.05) {$u_0$\\[1pt]\scriptsize$P(u_0)\le q_0$};
\node[pt] (a1) at (2.3,0) {}; \node[ul] at (2.3,-0.05) {$u_1$\\[1pt]\scriptsize$P(u_1)\le q_1$};
\node[pt] (a2) at (3.8,0) {}; \node[ul] at (3.8,-0.05) {$u_2$\\[1pt]\scriptsize$P(u_2)\le q_2$};
\node at (4.65,0.3) {$\cdots$};
\node[pt] (a3) at (5.5,0) {}; \node[ul] at (5.5,-0.05) {$u_{\ell-1}$\\[1pt]\scriptsize$P(u_{\ell-1})\le q_{\ell-1}$};
\node[pt] (a4) at (7.3,0) {}; \node[ul] at (7.3,-0.05) {$u_\ell$\\[1pt]\scriptsize$P(u_\ell)\le q_\ell$\\\scriptsize(largest $u_j\le t$)};
\node[pt] (a5) at (10.0,0) {}; \node[ul] at (10.0,-0.05) {$u_{\ell+1}$};
\draw[illiniorange,thick] (8.8,0.12) -- (8.8,-0.12) node[below] {$t$};
\draw[illiniblue,->] (a0) to[bend left=50] node[above,lab] {$2h_0$} (a1);
\draw[illiniblue,->] (a1) to[bend left=50] node[above,lab] {$2h_1$} (a2);
\draw[illiniblue,->] (a3) to[bend left=45] node[above,lab] {$2h_{\ell-1}$} (a4);
\draw[illiniorange,very thick,->] (a4) to[bend left=40] node[above] {$2h_\ell$} (a5);
\end{tikzpicture}
\end{center}
Take the largest $\ell$ with $u_\ell\le t$, so that the jump from $u_\ell$ to $u_{\ell+1}$ passes $t$. Since the jumps grow geometrically, the last one is a constant fraction of their total length, so $h_\ell\gtrsim u_{\ell+1}-u_0>t/2$. Hence
\[
P(t)\le P(u_\ell)\le q_\ell=q_{\ell+1}^{3/4}=e^{-3h_\ell^3/(2048\kappa)}\le e^{-ct^3/\kappa}.
\]
\end{proofof}

\subsubsection{Proof of the Square-Root Drop for Stable Functions}\label{sec:drop}

Let $f$ be stable and assume $P(s-2h)<1$, as otherwise the statement is trivial. Fix $r\in[s-h,s]$ and consider the level set $A_r=\{f<r\}$, so that $\mu(A_r)=1-P(r)>0$ for the uniform measure $\mu$.

\Cref{prop:sqrt} says that the shell between the thresholds $s-2h$ and $s$ has large probability mass. To prove it, we show that for each $r\in[s-h,s]$ the boundary of $A_r$ is large (\cref{lem:boundary}). By \cref{lem:inf} below, the boundary of $A_r$ is at most the difference in mass between $A_r$ and a slightly smaller set $A_{r'}$, so this difference is large. Integrating over $r$ will then show that the whole shell has large mass.

\begin{lemma}[Lower bound on the weighted boundary]\label{lem:boundary}
We have
\[
\frac{h^2}{2K}\big(P(r)-P(r-h)^2\big)\le\sum_{i\in[n]}\alpha_i\Inf_i(A_r).
\]
\end{lemma}

\begin{lemma}[Upper bound on the boundary in each direction]\label{lem:inf}
For every $i\in[n]$, we have
\[
\Inf_i(A_r)\le4P(r)\big(\ln P(r-8\alpha_i)-\ln P(r)\big).
\]
\end{lemma}

We first prove \cref{prop:sqrt} from the two lemmas and then prove the lemmas.

\begin{proofof}{\cref{prop:sqrt} for stable $f$}
Dividing the bound of \cref{lem:boundary} by $P(r)$, applying \cref{lem:inf} and using $P(r)\ge P(s)$ and $P(r-h)\le P(s-2h)$, we get for every $r\in[s-h,s]$,
\begin{equation}\label{eq:fixed-r}
\frac{h^2}{2K}\Big(1-\frac{P(s-2h)^2}{P(s)}\Big)\le4\sum_{i\in[n]}\alpha_i\big(\ln P(r-8\alpha_i)-\ln P(r)\big).
\end{equation}

We integrate this over $r\in[s-h,s]$. Since $f$ takes finitely many values, $\ln\frac1{P(\cdot)}$ is a nondecreasing step function and
\[
\int_{s-h}^s\big(\ln P(r-8\alpha_i)-\ln P(r)\big)dr=\int_{s-h}^s\sum_{v\in[r-8\alpha_i,r)}\big(\ln P(v^-)-\ln P(v^+)\big)dr\le8\alpha_i\ln\frac1{P(s)},
\]
where $v$ ranges over the points where $\ln\frac1{P(\cdot)}$ jumps and $P(v^-)$ and $P(v^+)$ are the limits of $P$ at $v$ from the left and from the right. Indeed, after swapping the sum and the integral, each jump is counted for $r$ in an interval of length $8\alpha_i$ and the jumps in $[s-h-8\alpha_i,s)$ add up to at most $\ln\frac1{P(s)}$. Therefore, since $\kappa=K\sum_{i\in[n]}\alpha_i^2$, we have
\[
\frac{h^3}{2K}\Big(1-\frac{P(s-2h)^2}{P(s)}\Big)\le32\ln\frac1{P(s)}\sum_{i\in[n]}\alpha_i^2=\frac{32\kappa}{K}\ln\frac1{P(s)}\le\frac{h^3}{16K},
\]
where the last step holds as $h^3\ge512\kappa\ln(1/P(s))$ by assumption. Hence $P(s-2h)^2\ge\frac78P(s)$. Since $P(s)\le\frac34\le(\frac78)^2$, this gives $P(s-2h)\ge\sqrt{\tfrac78P(s)}\ge P(s)^{3/4}$.
\end{proofof}

\medskip

\begin{proofof}{\cref{lem:inf}}
Let $B$ be the set of points that lie in $A_r^c$ or whose $i$-th neighbour lies in $A_r^c$. Then $\mu(B)=P(r)+\frac12\Inf_i(A_r)$ and we bound $\mu(B)$ in two ways:
\begin{itemize}
    \item First, $B$ is the union of two sets of measure $P(r)$, so $\mu(B)\le2P(r)$, that is, $\frac{\Inf_i(A_r)}{2P(r)}\le1$.
    \item Second, by the definition of $f_{\{i\}}$, we have $\max\{f(x),f(x^{(i)})\}=f_{\{i\}}(x_{[n]\setminus\{i\}})+8\alpha_i$, and therefore, $B=\{x\mid f_{\{i\}}(x_{[n]\setminus\{i\}})\ge r-8\alpha_i\}$. Hence, $\mu(B)\le P(r-8\alpha_i)$ since $f$ is stable, which yields $\tfrac{\Inf_i(A_r)}{2P(r)}\le\tfrac{P(r-8\alpha_i)}{P(r)}-1.$
\end{itemize}
Since $\min\{1,x-1\}\le2\ln x$ for $x\ge1$, applying this with $x=P(r-8\alpha_i)/P(r)$ gives $\Inf_i(A_r)\le4P(r)\big(\ln P(r-8\alpha_i)-\ln P(r)\big)$.
\end{proofof}

\medskip
\begin{proofof}{\cref{lem:boundary}}
We prove the lemma by coupling a uniform point $\bX$ of $\pmones$ with a point $\bX'$ of $A_r$ using \cref{lem:frozen}, which we view as moving $\bX$ to $\bX'$. At each point $x$, the coupling freezes the set $H(x)$ of coordinates $i$ whose certificates $\theta_i(x)$ are large compared to $\alpha_i$. Since the move ends in $A_r=\{f<r\}$, it must lower $f$ whenever $\bX$ starts in the tail $\{f\ge r\}$. We call this the ``demand''. Since the move changes only coordinates with small certificates, the boundary of $A_r$ limits how much it can lower $f$. We call this the ``capacity'', as for a cut in a network. Comparing the two shows that the boundary of $A_r$ must be large.
\medskip

\begin{figure}[ht]
\centering
\begin{tikzpicture}[scale=0.7]
\fill[blue!20] (0,0) rectangle (7,4);
\fill[blue!8] (3.6,4) .. controls (4.2,2.4) and (5.3,1.55) .. (7,1.3) -- (7,4) -- cycle;
\fill[white] (4.5,4) .. controls (5.0,2.85) and (5.9,2.25) .. (7,2.05) -- (7,4) -- cycle;
\draw (3.6,4) .. controls (4.2,2.4) and (5.3,1.55) .. (7,1.3);
\draw (4.5,4) .. controls (5.0,2.85) and (5.9,2.25) .. (7,2.05);
\draw[thick] (0,0) rectangle (7,4);
\node at (2.0,2.5) {$f<r-h$};
\node at (6.0,3.5) {$f\ge r$};
\fill (6.0,2.7) circle (1.6pt) node[right] {$\bX$};
\fill (2.0,1.1) circle (1.6pt) node[left] {$\bX'$};
\draw[-{Stealth}] (5.95,2.65) .. controls (4.6,1.2) .. (2.1,1.1);
\end{tikzpicture}
\caption{The sets in the proof of \cref{lem:boundary}, with areas roughly proportional to probability mass. The shaded region is $A_r=\{f<r\}$ and its darker part is $\{f<r-h\}$. The coupling moves a uniform point $\bX$ to a point $\bX'$ of $A_r$. Since most of $A_r$ lies in $\{f<r-h\}$, a point $\bX$ in the tail $\{f\ge r\}$ is typically moved down by about $h$.}
\label{fig:drop}
\end{figure}
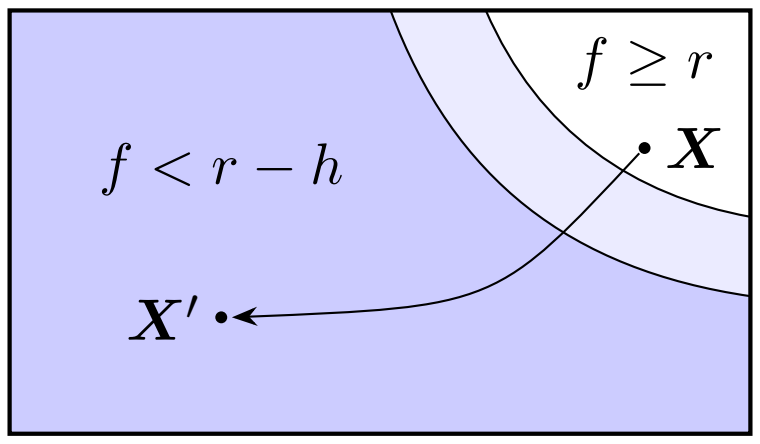

\noindent\underline{\emph{The frozen coordinates.}} Let $L=8K/h$. Call a coordinate $i$ \emph{expensive} for $x$ if $\theta_i(x)>L\alpha_i$ and \emph{cheap} otherwise, and let $H(x)\subseteq[n]$ be the set of expensive coordinates of $x$. By \cref{eq:onesided-Tal}, changing a cheap coordinate $i$ of $x$ lowers $f$ by at most $L\alpha_i$. For expensive coordinates there is no such bound in terms of $\alpha$, which is why the coupling keeps them fixed. Since $\|\theta(x)\|_1\le K$, the expensive coordinates have small total weight:
\begin{equation}\label{eq:expensive}
\alpha(H(x))\le K/L=h/8.
\end{equation}
To freeze $H(x)$ in \cref{lem:frozen}, we need its interior in $A_r$ to be large.

\begin{claim}\label{clm:freeze}
The $H(x)$-interior of $A_r$ is $\gamma$-heavy for every $x\in\pmones$, where $\gamma=1-P(r-h)$.
\end{claim}
\begin{proof}
Let $H=H(x)$. A point $x'$ lies in $\intr_H(A_r)$ if the supremum of $f$ over the points obtained from $x'$ by changing coordinates in $H$ is below $r$. By the definition of $f_H$, this supremum is $f_H(x'_{[n]\setminus H})+8\alpha(H)$. Hence
\[
\mu(\intr_H(A_r))=\Pr\big[f_H(\bX_{[n]\setminus H})<r-8\alpha(H)\big]\ge1-P(r-8\alpha(H))\ge1-P(r-h)=\gamma,
\]
where the first inequality holds since $f$ is stable and the second holds by \cref{eq:expensive}.
\end{proof}

\medskip
Apply \cref{lem:frozen} to $A_r$ with the frozen set $H(x)$ at each point $x$. Let $(\bX,\bX')$ be the resulting coupling and for $u\in[r-h,r]$ let $\mathcal E_u$ be the event $f(\bX')<u\le f(\bX)$ that the move crosses $u$.\\

\noindent\underline{\emph{Demand.}} The set $\{f<r-h\}$ is contained in $A_r$ and has measure $1-P(r-h)$. So unless $P(r-h)$ is large, most of $A_r$ lies in $\{f<r-h\}$ (see \Cref{fig:drop}) and the move crosses each threshold $u\in[r-h,r]$ with large probability. To make this precise, fix such a  $u$. The point $\bX$ starts at or above $u$, meaning $f(\bX)\ge u$, with probability $P(u)$. The move then fails to cross $u$ only if $\bX'$ also ends at or above $u$. Since $\bX'\in A_r$, this means $u\le f(\bX')<r$. The set $\{u\le f<r\}$ has measure $P(u)-P(r)$, so property~(ii) of \cref{lem:frozen} gives $\Pr[f(\bX')\ge u]\le(P(u)-P(r))/\gamma$. Hence
\begin{align*}
\Pr_{\bX,\bX'}[\mathcal E_u]\ge\Pr[f(\bX)\ge u]-\Pr[f(\bX')\ge u]&\ge P(u)-\frac{P(u)-P(r)}{\gamma}\\
&=\frac{P(r)-(1-\gamma)P(u)}{\gamma}\ge\frac{P(r)-P(r-h)^2}{\gamma},
\end{align*}
where the last inequality uses $1-\gamma=P(r-h)$ and $P(u)\le P(r-h)$.\\

\noindent\underline{\emph{Capacity.}} Since the move changes only cheap coordinates, the boundary of $A_r$ limits how much it can lower $f$. Indeed, by property~(i) of \cref{lem:frozen}, every coordinate on which $\bX$ and $\bX'$ differ is cheap for $\bX$, so $f(\bX)-f(\bX')\le L\sum_{i\in[n]}\alpha_i\ind[\bX_i\ne\bX'_i]$. Since the right hand side is nonnegative, the same bound holds for $(f(\bX)-f(\bX'))_+$. Taking expectations and using property~(iii) of \cref{lem:frozen},
\[
\E_{\bX,\bX'}\big[(f(\bX)-f(\bX'))_+\big]\le L\sum_{i\in[n]}\alpha_i\Pr_{\bX,\bX'}[\bX_i\ne\bX'_i]\le\frac L{4\gamma}\sum_{i\in[n]}\alpha_i\Inf_i(A_r).
\]

\noindent\underline{\emph{Integrating over thresholds.}} The demand bound concerns each threshold separately, while the capacity bound concerns how small the value of $f$ becomes. To link them, note that for each pair the thresholds $u\in[r-h,r]$ crossed by the move form an interval of length at most $(f(\bX)-f(\bX'))_+$, so $\int_{r-h}^r\ind[\mathcal E_u]du\le(f(\bX)-f(\bX'))_+$. Taking expectations, the demand and capacity bounds give
\[
\frac{h\big(P(r)-P(r-h)^2\big)}{\gamma}\le\int_{r-h}^r\Pr_{\bX,\bX'}[\mathcal E_u]du\le\frac L{4\gamma}\sum_{i\in[n]}\alpha_i\Inf_i(A_r),
\]
where the first inequality integrates the demand bound over $u\in[r-h,r]$, an interval of length $h$. This proves the lemma since $L/4=2K/h$.
\end{proofof}

\subsubsection{Removing Stability}\label{sec:unstable}

For general $f$, we replace the tail $P$ of $f$ by the largest tail among its shifted restrictions,
\[
P_*(s)=\sup_{T\subseteq[n]}\Pr[f_T(\bX_{[n]\setminus T})\ge s].
\]
Since $f_\emptyset=f$, we have $P\le P_*$, with equality exactly when $f$ is stable. The proof of \cref{thm:cubic} for stable $f$ used only two facts about $P$: that $P(u_0)\le\frac34$ at the starting point $u_0=t/2>0$ and \cref{prop:sqrt}. We show that both hold for $P_*$.

\begin{lemma}[Starting point]\label{lem:start}
We have $P_*(u_0)\le\frac34$ for the starting point $u_0=t/2$.
\end{lemma}
\begin{proof}
Fix $T\subseteq[n]$. By \cref{eq:twosided-Tal}, changing the coordinates of $x$ in $T$ raises $f$ by at most $\sum_{j\in T}\theta_j(x)$, which has expectation $\alpha(T)$. So by Markov's inequality, $\sup_{y\in\pmone^T}f(y,\bX_{[n]\setminus T})-f(\bX)$ exceeds $8\alpha(T)$ with probability at most $\frac18$. Since $\Pr[f(\bX)>0]\le\frac12$ and $u_0>0$, we get $\Pr[f_T(\bX_{[n]\setminus T})\ge u_0]\le\Pr[f_T(\bX_{[n]\setminus T})>0]\le\frac12+\frac18\le\frac34$.
\end{proof}

{
\begin{proposition}[Square-root drop for $P_*$]\label{prop:sqrt-star}
Let $h>0$ and $s\in\R$ with $e^{-h^3/(512\kappa)}\le P_*(s)\le\frac34$. Then $P_*(s-2h)\ge\sqrt{\tfrac78P_*(s)}\ge P_*(s)^{3/4}$.
\end{proposition}
\begin{proof}
The proof of \cref{prop:sqrt} for stable $f$ first shows \cref{eq:fixed-r} for every $r\in[s-h,s]$. The rest of that proof integrates \cref{eq:fixed-r} over $r$ and uses only that $P$ is a nonincreasing step function. Since $P_*$ is also a nonincreasing step function, to prove \cref{prop:sqrt-star}, it suffices to show \cref{eq:fixed-r} with $P_*$ in place of $P$, that is, for every $r\in[s-h,s]$,
\begin{equation}\label{eq:fixed-r-star}
\frac{h^2}{2K}\Big(1-\frac{P_*(s-2h)^2}{P_*(s)}\Big)\le4\sum_{i\in[n]}\alpha_i\big(\ln P_*(r-8\alpha_i)-\ln P_*(r)\big).
\end{equation}
We may assume $P_*(s-2h)<1$. Fix $r\in[s-h,s]$, let $T$ be the subset of coordinates that attains the supremum in $P_*(r)$ and run the proofs of \cref{lem:boundary,lem:inf} for $f_T$ on $\pmone^{[n]\setminus T}$ in place of $f$, with $A_r=\{f_T<r\}$. The following steps change.
\begin{enumerate}[label=(\roman*),ref=(\roman*)]
    \item \emph{Certificates.} In the proof of \cref{lem:boundary}, we need certificates for $f_T$. For this, we use the certificates $\theta'(z)$, which come from restricting $\theta(y_z,z)$ to the coordinates in $[n]\setminus T$, where $y_z$ attains the supremum in $f_T(z)$. They have $\ell_1$-cost at most $K$ and satisfy \cref{eq:onesided-Tal}, since $f_T(z)-f_T(z')\le f(y_z,z)-f(y_z,z')\le\sum_{i\in[n]\setminus T}\theta'_i(z)\ind[z_i\ne z'_i]$.
    \item \emph{Stability.} Stability is used only in \cref{clm:freeze} and in the proof of \cref{lem:inf}, to bound the tail of the shifted restriction of $f$ on a set $S$ by $P$, with $S=H$ and $S=\{i\}$ respectively. For $S\subseteq[n]\setminus T$, the shifted restriction of $f_T$ on $S$ is $f_{T\cup S}$, since $\sup_{y\in\pmone^S}f_T(y,z)-8\alpha(S)=f_{T\cup S}(z)$ for $z\in\pmone^{[n]\setminus(T\cup S)}$. So, by the definition of $P_*$, its tail $\Pr[f_{T\cup S}(\bX_{[n]\setminus(T\cup S)})\ge u]\le P_*(u)$ for every $u$. Hence, \cref{clm:freeze} holds with $\gamma=1-P_*(r-h)$, as $\mu(\intr_H(A_r))\ge1-P_*(r-8\alpha(H))\ge1-P_*(r-h)$, and $\mu(B)\le P_*(r-8\alpha_i)$ in the proof of \cref{lem:inf}.
    \item \emph{The tail.} The remaining uses of $P$ are in the demand bound and in $\mu(B)=P(r)+\frac12\Inf_i(A_r)\le2P(r)$. There we replace $P$ by the tail of $f_T$, which satisfies $\Pr[f_T(\bX_{[n]\setminus T})\ge r]=P_*(r)$ by the choice of $T$ and $\Pr[f_T(\bX_{[n]\setminus T})\ge u]\le P_*(u)\le P_*(r-h)$ for $u\in[r-h,r]$. These steps use only these two properties, so \cref{lem:boundary,lem:inf} hold with $P_*$ in place of $P$ and with $i$ ranging over $[n]\setminus T$.
    \item \emph{The sum.} As in the proof of \cref{prop:sqrt}, the two lemmas now give \cref{eq:fixed-r-star} with the sum over $[n]\setminus T$ in place of $[n]$. The terms for $i\in T$ are nonnegative since $P_*$ is nonincreasing, so this sum is at most the sum over $[n]$, which proves \cref{eq:fixed-r-star}.\qedhere
\end{enumerate}
\end{proof}
}

\begin{proofof}{\cref{thm:cubic}}
By \cref{lem:start} and \cref{prop:sqrt-star} for $P_*$, the proof of \cref{thm:cubic} for stable $f$ applies with $P_*$ in place of $P$ and gives $P_*(t)\le e^{-ct^3/\kappa}$. Since $\Pr[f(\bX)\ge t]=P(t)\le P_*(t)$, this proves the theorem.
\end{proofof}

\subsubsection{A One-Sided Form of the Cubic Bound}

To prove \cref{thm:tail} in \Cref{sec:tal}, we apply the prior argument to a modified function that has only one-sided certificates, whose weights $\alpha$ are not the average of its certificates and whose starting bound comes from Marton's coupling rather than from the median. We therefore record what the proof of the upper tail in \cref{thm:cubic} uses:
\begin{itemize}
    \item The two-sided condition~\cref{eq:twosided-Tal}, $\mathrm{med}(f)=0$ and $\alpha=\E[\theta(\bX)]$ appear only in \cref{lem:start}, where they give the starting bound $P_*(u_0)\le\frac34$.
    \item Every other step uses only the one-sided condition~\cref{eq:onesided-Tal}, $\|\theta(x)\|_1\le K$ and $\alpha\ge0$. So the proof works for an arbitrary weight vector $\alpha\in\R^n_{\ge0}$ in place of $\E[\theta(\bX)]$, with $f_T$ and $P_*$ defined using $\alpha$, once we assume the starting bound. 
\end{itemize}

This gives the following.

\begin{theorem}[One-sided cubic bound]\label{thm:general}
Let $f\colon\pmones\to\R$ have certificates $\theta$ satisfying the one-sided condition~\cref{eq:onesided-Tal} with $\|\theta(x)\|_1\le K$ for every $x \in \pmones$. Let $\alpha\in\R^n_{\ge0}$ and $t>0$. Define $f_T$ and $P_*$ as above with these weights. If $P_*(t/2)\le\frac34$, then $\Pr[f(\bX)\ge t]\le\exp(-ct^3/(K\|\alpha\|_2^2))$.
\end{theorem}

\subsection{Adding the Talagrand Term}\label{sec:tal}

We now prove \cref{thm:tail} in general. We apply \cref{thm:general} to the coordinates where the averaged certificate gives the better bound and handle the remaining coordinates with Marton's coupling, which gives the starting bound $P_*(u)\le\frac34$ required by \cref{thm:general}.

As before, we may assume that the median is $\mathrm{med}(f)=0$ and bound only the upper tail $p\coloneqq\Pr[f(\bX)\ge t]$, which is at most $\frac12$ since $\mathrm{med}(f)=0$. We may also assume $p>0$. With $b_i=\E[\theta_i(\bX)^2]$, we split the coordinates as $[n]=J\sqcup I$, where $I\coloneqq\{i:b_i<\frac Kt\alpha_i^2\}$, so that
\begin{equation}\label{eq:split}
V(t)=\frac{\kappa(J)}t+b(I),
\end{equation}
where $\kappa(J)=K\sum_{j\in J}\alpha_j^2$ and $b(I)=\sum_{i\in I}b_i$. We write points as $x=(z,v)$ with $z\in\pmone^J$ and $v\in\pmone^I$. Accordingly, $\bX=(\bZ,\bV)$ with $\bZ\in\pmone^J$ and $\bV\in\pmone^I$ independent and uniform.

\paragraph{Reduction to the Coordinates in $J$.} To handle the coordinates in $I$, we consider a modified function $\tilde f$, defined only on the coordinates in $J$, obtained by averaging only the largest values of $f$ over the coordinates in $I$. Concretely, let $m=\lceil p2^{|I|}/2\rceil$ and let $\tilde f(z)$ be the average of the $m$ largest values of $f(z,\cdot)$. Let $\sigma=\sqrt{b(I)\ln(2e/p)}$.

We will apply {\cref{thm:general}} to $\tilde f-16\sigma$ on $\pmone^J$ {with the weights $(\alpha_j)_{j\in J}$}, so that $K\|\alpha\|_2^2$ is replaced by $\kappa(J)$. The following lemma shows that $\tilde f$ keeps the bulk of the tail of $f$ and gives the hypotheses of \cref{thm:general}.

\begin{lemma}[Top average]\label{lem:top}
The function $\tilde f$ has the following properties.
\begin{enumerate}[label=(\alph*),ref=(\alph*)]
    \item $\Pr[\tilde f(\bZ)\ge t]\ge p/2$.
    \item $\tilde f$ has certificates $\eta\colon\pmone^J\to\R^J_{\ge0}$ satisfying \cref{eq:onesided-Tal} with $\|\eta(z)\|_1\le K$ for every $z$.
    \item For every $T\subseteq J$ and $u>16\sigma$, the shifted restriction $\tilde f_T$ of $\tilde f$ satisfies $\Pr[\tilde f_T(\bZ_{J\setminus T})\ge u]\le\frac34$.
\end{enumerate}
\end{lemma}

Property~(c) replaces \cref{lem:start}, and the shift $16\sigma$, which comes from Marton's coupling on the coordinates in $I$, gives the Talagrand term $b(I)$.

\paragraph{Proof of \cref{thm:tail}.} If $t\le32\sigma$, then $p\le2e\cdot e^{-ct^2/b(I)}$ by the definition of $\sigma$, which is already of the desired form since $V(t)\ge b(I)$ and $p\le\frac12$. Otherwise $t-16\sigma\ge t/2$. The shifted restrictions of $\tilde f-16\sigma$ are $\tilde f_T-16\sigma$, so by property~(c) of \cref{lem:top}, $\tilde f-16\sigma$ satisfies the starting bound $P_*(u)\le\frac34$ at every $u>0$. With property~(b), \cref{thm:general} therefore applies to $\tilde f-16\sigma$ on $\pmone^J$ with the threshold $t-16\sigma$. Together with property~(a), it gives
\[
\frac p2\le\Pr[\tilde f(\bZ)\ge t]=\Pr[\tilde f(\bZ)-16\sigma\ge t-16\sigma]\le\exp\big(-c(t-16\sigma)^3/\kappa(J)\big)\le\exp\big(-ct^3/(8\kappa(J))\big).
\]
Since $V(t)=\kappa(J)/t+b(I)$, the two cases give $p\le e^{-c't^2/V(t)}$ for an absolute constant $c'>0$.

\subsubsection{Proof of the Top Average Lemma\texorpdfstring{ (\Cref{lem:top})}{}}\label{sec:top}

\begin{enumerate}[label=(\alph*),ref=(\alph*)]
        \item Call $z$ good if $\Pr[f(z,\bV)\ge t]\ge p/2$. For good $z$, at least $m=\lceil p2^{|I|}/2\rceil$ of the values of $f(z,\cdot)$ are at least $t$, so $\tilde f(z)\ge t$. Since $p=\E_{\bZ}\Pr_{\bV}[f(\bZ,\bV)\ge t]\le\Pr[\bZ\text{ good}]+p/2$, we get $\Pr[\tilde f(\bZ)\ge t]\ge\Pr[\bZ\text{ good}]\ge p/2$.

        \item We obtain certificates for $\tilde f$ by averaging those of $f$ over the same points that $\tilde f$ averages over. Namely, for $z\in\pmone^J$, let $Q_z\subseteq\pmone^I$ be the set of the $m$ points $v$ where $f(z,v)$ is largest, so that $\tilde f(z)=\E_{\bV \in Q_z}[f(z,\bV)]$. Let $\eta_j(z)=\E_{\bV \in Q_z}[\theta_j(z,\bV)]$ for $j\in J$, so that $\|\eta(z)\|_1\le K$. For $z'\in\pmone^J$, the points $(z,v)$ and $(z',v)$ differ only in the coordinates $j$ with $z_j\ne z'_j$, so \cref{eq:onesided-Tal} for $f$ gives
    \[
    \tilde f(z')\ge\E_{\bV \in Q_z}[f(z',\cdot)]\ge\E_{\bV \in Q_z}\Big[f(z,\bV)-\sum_{j:z_j\ne z'_j}\theta_j(z,\bV)\Big]=\tilde f(z)-\sum_{j:z_j\ne z'_j}\eta_j(z),
    \]
    where the first inequality holds since $\tilde f(z')$ is the average of the $m$ largest values of $f(z',\cdot)$.

 \item Fix $T\subseteq J$. We show that
    \begin{equation}\label{eq:gap}
    \E\Big[\Big(\sup_{y\in\pmone^T}\tilde f(y,\bZ_{J\setminus T})-f(\bX)\Big)_+\Big]\le\alpha(T)+2\sigma.
    \end{equation}
    As in the proof of \cref{lem:start}, Markov's inequality and $\Pr[f(\bX)>0]\le\frac12$ turn \cref{eq:gap} into $\Pr[\tilde f_T(\bZ_{J\setminus T})>16\sigma]\le\frac34$, since $\tilde f_T=\sup_y\tilde f(y,\cdot)-8\alpha(T)$. This proves (c).

    To prove \cref{eq:gap}, fix $z\in\pmone^J$, pick $y\in\pmone^T$ maximizing $\tilde f(y,z_{J\setminus T})$ and let $w=(y,z_{J\setminus T})$. Then $\tilde f(w)$ is the average of $f(w,\cdot)$ over $Q_w$ and $\Pr[\bV\in Q_w]\ge p/2$. Since $(r+s)_+\le r_++|s|$,
\begin{equation}\label{eq:two-terms}
\E\big[(\tilde f(w)-f(z,\bV))_+\big]\le\big(\tilde f(w)-\E[f(z,\bV)]\big)_++\E\big[|f(z,\bV)-\E[f(z,\bV)]|\big].
\end{equation}
For the first term in \cref{eq:two-terms}, couple $\bV$ with a uniform point $\bV'$ of $Q_w$ using \cref{lem:marton}. Since $(w,\bV')$ and $(z,\bV)$ differ only in $T$ and where $\bV$ and $\bV'$ differ, \cref{eq:twosided-Tal}, Cauchy-Schwarz and \cref{lem:marton} give, as in the calculation after \cref{lem:marton},
\[
\tilde f(w)-\E_{\bV}[f(z,\bV)]=\E_{\bV,\bV'}\big[f(w,\bV')-f(z,\bV)\big]\le\E\Big[\sum_{j\in T}\theta_j(z,\bV)\Big]+\sqrt{\E\Big[\sum_{i\in I}\theta_i(z,\bV)^2\Big]\ln(2/p)}.
\]
For the second term in \cref{eq:two-terms}, the Poincar\'e inequality on $\pmone^I$ gives
\[
\E_{\bV}\big[|f(z,\bV)-\E_{\bV}[f(z,\bV)]|\big]\le\mathrm{Var}_{\bV}[f(z,\bV)]^{1/2}\le\tfrac12\E_{\bV}\Big[\sum_{i\in I}\theta_i(z,\bV)^2\Big]^{1/2},
\]
since by \cref{eq:twosided-Tal} changing a coordinate $i\in I$ changes $f(z,\cdot)$ by at most $\theta_i(z,\cdot)$. Adding the two bounds and averaging over $z$ with Jensen's inequality gives \cref{eq:gap}, since $\E\big[\sum_{i\in I}\theta_i(\bX)^2\big]=b(I)$.
\end{enumerate}

\section{Applications to Bounded Polynomials and Quantum Speedups}\label{sec:appendix}

In this section we prove \cref{thm:sim}, \cref{cor:entropy} and \cref{thm:bpp}, which are stated in \Cref{sec:apps}. The relevant definitions and notation are given in \Cref{sec:prelim}.

\paragraph{Decision Tree Simulation.}

\begin{proof}[\normalfont\bfseries Proof of \Cref{thm:sim}]
We first construct a decision tree $T'$ that we truncate to obtain the desired tree $T$. Suppose we are at an intermediate node $\rho$. If there is a coordinate $i$ that has not been queried and $\E_{\bX\in C_\rho}[\theta_i(\bX)] > \gamma$ where $\gamma=O(\eps^3/(K^2\ln(2/\delta)))$, we query it, choosing any one of them if there are multiple. Otherwise, every unqueried coordinate $i$ satisfies $\E_{\bX\in C_\rho}[\theta_i(\bX)]\le \gamma$. In this case, we stop and output $\mathrm{med}(f_\rho)$. We truncate this tree $T'$ at depth $D = O(K\gamma^{-1}\log(2/\delta))$ and output $\mathrm{med}(f_\rho)$ at each leaf $\rho$ created by the truncation to obtain the final tree $T$. 

An error in $T$ can occur on an input $x$ only if it reaches a leaf $\rho$ with $|f(x)-\mathrm{med}(f_{\rho})|>\eps$, or if the tree $T'$ is truncated. We claim that each case has probability at most $\delta/2$.

\begin{enumerate}

    \item  If $\rho$ is a leaf, then since points of $C_\rho$ differ only in unqueried coordinates and $\E_{\bX\in C_\rho}[\theta_i(\bX)]\le\gamma$ for every unqueried coordinate $i$, we have
    \[
    V(\eps)\le\frac{K}{\eps}\sum_i\E_{\bX\in C_\rho}[\theta_i(\bX)]^2\le\frac{K\gamma}{\eps}\sum_i\E_{\bX\in C_\rho}[\theta_i(\bX)]\le\frac{K^2\gamma}{\eps},
    \]
    where the sums are over the coordinates that have not been queried and the last step uses $\|\theta(x)\|_1\le K$. So $\Pr_{\bX\in C_\rho}\bigl[|f(\bX)-\mathrm{med}(f_{\rho})|>\eps\bigr]\le\delta/2$ by \cref{thm:tail}.
    
    \item If $\rho$ is a leaf that is obtained by truncation, let us consider the path that continues at that node in the untruncated tree $T'$. For any node $\sigma$, define the potential $R(\sigma)=\E_{\bX\in C_\sigma}\bigl[\sum_i\theta_i(\bX)\bigr]$ where the sum is over the coordinates that have not been queried. Note that this is nonnegative and bounded by $K$. Furthermore, if we make a query at any node then the potential decreases by at least $\gamma$ on average. This implies that the average number of queries starting from any node $\sigma$ in $T'$ is at most $K/\gamma$. So by Markov's inequality, the probability that the path continues for more than $2K/\gamma$ further queries is at most $\frac12$. Since this holds at every node, dividing the path into blocks of $2K/\gamma$ queries, we note that each block that begins survives with probability at most $\frac12$ and hence the probability that $\log_2(2/\delta)$ consecutive blocks survive is at most $\delta/2$.\qedhere
\end{enumerate}
\end{proof}

\paragraph{High-Entropy Distributions.}

\begin{proof}[\normalfont\bfseries Proof of \Cref{cor:entropy}]
Apply \cref{thm:aa} with $\delta'$ in place of $\delta$, so that $|p(x)-T(x)|>\eps$ holds with probability at most $\delta'$ under the uniform distribution. In part~(a), $\nu(x)\le2^{k-n}$ for every $x$, so this probability is at most $2^k\delta'$ under $\nu$ and we take $\delta'=2^{-k}\delta$. In part~(b), the relative entropy of $\nu$ with respect to the uniform distribution is $n-H(\nu)\le k$, so by the data processing inequality this probability is at most $(k+1)/\log_2(1/\delta')$ under $\nu$ and we take $\log_2(1/\delta')=(k+1)/\delta$.
\end{proof}

\paragraph{PromiseBPP vs PromiseBQP.}\mbox{}\\[6pt]
\noindent To prove \cref{thm:bpp}, we need the following definition: for a given $q$-query quantum algorithm with projections $P_i$ and intermediate states $\psi_t(x)$ as before, the \emph{query weight} of coordinate $i$ is defined as $W_i(x)=\sum_{t=1}^q\|P_i\psi_t(x)\|^2$. Each $\psi_t(x)$ is a unit vector, so $\sum_iW_i(x)\le q$. Let $p: \pmones \to [0,1]$ be the acceptance probability of the algorithm and  let $\alpha=\min\{\Pr[p(\bX)\le1/3],\Pr[p(\bX)\ge2/3]\}$. \cite{LiYang} note that by the hybrid argument of \cite{BBBV}, 
\begin{equation}\label{eqn:weight}
    |p(x)-p(y)|^2\ \le\ 4q\sum_{i:x_i\ne y_i}W_i(x)\qquad\text{for all }x,y.
\end{equation}
\cite{LiYang} then show that if $\max_i \E[W_i(\bX)] \ge 1/\poly(q, \log(1/\alpha))$ where $\alpha>0$ then the PromiseBPP vs PromiseBQP question is equivalent in the unrelativized and random oracle settings. Note that the right hand side of \eqref{eqn:weight} bounds the squared difference, so the weights $W_i$ are not certificates satisfying \cref{eq:twosided-Tal} and cannot be used directly to obtain a polylogarithmic dependence. Despite this, one can easily prove the desired implication using \cref{thm:aa}, which gives \cref{thm:bpp} by the result of \cite{LiYang}.

\begin{proof}[\normalfont\bfseries Proof of \Cref{thm:bpp}]
    First, use \cref{thm:aa} to obtain a decision tree with $\eps=1/50$ and $\delta=\alpha/100$. Since the tree errs only on measure $\alpha/100$, while $\{p\ge\frac23\}$ and $\{p\le\frac13\}$ each have measure at least $\alpha$, the average $\E_{\bX\in C_\rho}[p(\bX)]$ exceeds $0.6$ for some leaf $\rho$ and is below $0.4$ for another. Since $\bar p=\E_{\bX\in\pmones}[p(\bX)]$ lies on one side of $\frac12$, one of these two leaves, say $\rho$, satisfies $|\E_{\bX\in C_\rho}[p(\bX)]-\bar p|\ge0.1$. Let $S_\rho \subseteq [n]$ be the coordinates fixed by the subcube $C_\rho$. Sample a uniformly random $\bX \in \pmones$ and sample $\bY \in \pmones$ by setting $\bY_i=\bX_i$ if $i \notin S_\rho$ and $\bY_i \in \pmone$ to be equal to the value fixed by $\rho$ otherwise, so that $\bY$ is uniform on $C_{\rho}$. Then, $\bX$ and $\bY$ can only disagree on $S_{\rho}$ whose size is at most the depth $D \asymp q^6 \log^2(2/\alpha)$. Therefore, by Jensen's inequality
\[
\begin{aligned}
|\E_{\bX \in C_\rho}[p(\bX)]-\bar{p}|^2 &\le\E|p(\bY)-p(\bX)|^2\\
&\le 4q\sum_{i\in S_{\rho}}\E_{\bX \in \pmones}[W_i(\bX)] \le 4qD\cdot\max_i\E_{\bX \in \pmones}[W_i(\bX)].
\end{aligned}
\]
Since the left hand side is $\Omega(1)$, this shows that $\max_i \E[W_i(\bX)] \gtrsim q^{-7}\log^{-2}(2/\alpha)$. This proves \cite[Conjecture 2]{LiYang}, so \cite[Theorem 2]{LiYang} gives \cref{thm:bpp}.
\end{proof}

\section{LLM Methodology} 

We follow the guidelines developed by the AI+TCS working group at the Simons Institute for the Theory of Computing, UC Berkeley~\cite{TCSAI} for transparently reporting the usage of LLM-based tools. Departing from one of the recommendations in the working group report, throughout the discussion below, we refer generically to LLM-based tools rather than naming particular systems to avoid implying an endorsement.

\begin{center}
\begin{tabular}{@{}l@{\hspace{0.5em}}c@{\hspace{5em}}l@{\hspace{0.5em}}c@{}}
\multicolumn{4}{c}{\textbf{Use of LLM-based tools}} \\[12pt]
Asking the research question & \no &
Coming up with the approach & \no \\[2pt]
Proof development & \yes &
Writing and exposition & \no \\[2pt]
Checking for bugs & \no &
Other supporting tasks & \yes
\end{tabular}
\end{center}

\noindent As per the guidelines in the AI+TCS report, Yes refers to co-author level usage in the first four categories and to any substantial usage in the last two. We elaborate on these below.
\smallskip

\noindent\textbf{Asking the research question/Coming up with the approach.} Many of the questions and ideas in this paper have been in development since 2020, including the optimal transport approach via couplings with frozen coordinates. LLM-based tools were not involved in this process. The quantitative Butterfly lemma of~\cite{Tur} turned out to give exactly the coupling that was needed.

\smallskip
\noindent\textbf{Proof development.} LLM-based tools were helpful in quickly prototyping proofs of some lemmas based on proof ideas which were subsequently simplified by the authors. LLM-based tools were also helpful in finding counterexamples and tight examples to certain intermediate conjectures and results presented here. 

\smallskip
\noindent\textbf{Writing and exposition.} The initial draft of the paper was written by the authors in the old-fashioned way. During this process LLM-based tools were used occasionally for suggestions, generating tables or figures, LaTeX assistance and proofreading. Subsequently, the draft was polished over several rounds, in which the authors revised the text and used LLM-based tools to suggest rewordings and edits. At each step, the authors decided whether and how to incorporate suggestions and no changes were applied automatically. All mathematical arguments and citations were independently verified by the authors.

\smallskip
\noindent\textbf{Checking for bugs.} We also used LLM-based tools to check the proofs in this paper, but they did not find any consequential errors.

\smallskip
\noindent\textbf{Other supporting tasks.} As discussed before, LLM-based tools were used occasionally for suggestions, generating tables or figures, LaTeX assistance, bibliography searches and proofreading. The authors decided whether and how to incorporate suggestions and no changes were applied automatically. 

{\small
\let\oldthebibliography\thebibliography
\renewcommand{\thebibliography}[1]{\oldthebibliography{#1}\setlength{\itemsep}{0pt}}
\bibliographystyle{alpha}
\bibliography{refs}

\newcommand{\etalchar}[1]{$^{#1}$}
\begin{thebibliography}{BDST26b}

\bibitem[AA14]{AA14}
Scott Aaronson and Andris Ambainis.
\newblock The need for structure in quantum speedups.
\newblock {\em Theory of Computing}, 10(6):133--166, 2014.

\bibitem[AA18]{AA:forrelation}
Scott Aaronson and Andris Ambainis.
\newblock Forrelation: A problem that optimally separates quantum from classical computing.
\newblock {\em SIAM Journal on Computing}, 47(3):982--1038, 2018.

\bibitem[ABD26]{ABD26}
Avantika Agarwal and Shalev Ben-David.
\newblock Oracle separations for the quantum-classical polynomial hierarchy.
\newblock In {\em 17th Innovations in Theoretical Computer Science Conference ({ITCS} 2026)}, volume 362 of {\em LIPIcs}, pages 2:1--2:22. Schloss Dagstuhl -- Leibniz-Zentrum f{\"u}r Informatik, 2026.

\bibitem[ABDK21]{ABDK21}
Anurag Anshu, Shalev Ben-David, and Srijita Kundu.
\newblock On query-to-communication lifting for adversary bounds.
\newblock In {\em 36th Computational Complexity Conference ({CCC} 2021)}, volume 200 of {\em LIPIcs}, pages 30:1--30:39. Schloss Dagstuhl -- Leibniz-Zentrum f{\"u}r Informatik, 2021.

\bibitem[ABP19]{ABP19}
Srinivasan Arunachalam, Jop Bri{\"e}t, and Carlos Palazuelos.
\newblock Quantum query algorithms are completely bounded forms.
\newblock {\em SIAM Journal on Computing}, 48(3):903--925, 2019.

\bibitem[AKV02]{AKV02}
Noga Alon, Michael Krivelevich, and Van~H. Vu.
\newblock On the concentration of eigenvalues of random symmetric matrices.
\newblock {\em Israel Journal of Mathematics}, 131:259--267, 2002.

\bibitem[BBBV97]{BBBV}
Charles~H. Bennett, Ethan Bernstein, Gilles Brassard, and Umesh Vazirani.
\newblock Strengths and weaknesses of quantum computing.
\newblock {\em SIAM Journal on Computing}, 26(5):1510--1523, 1997.

\bibitem[BBC{\etalchar{+}}01]{BBCMW01}
Robert Beals, Harry Buhrman, Richard Cleve, Michele Mosca, and Ronald de~Wolf.
\newblock Quantum lower bounds by polynomials.
\newblock {\em Journal of the {ACM}}, 48(4):778--797, 2001.

\bibitem[BDST26a]{AAexposition}
Guy Blanc, Jordan Docter, Carmen Strassle, and Li-Yang Tan.
\newblock Proof of the {A}aronson-{A}mbainis conjecture: An exposition.
\newblock arXiv:2611.11626, 2026.

\bibitem[BDST26b]{LiYang}
Guy Blanc, Jordan Docter, Carmen Strassle, and Li-Yang Tan.
\newblock Quantum speedups require structure or depth.
\newblock In {\em Proceedings of the 67th Annual Symposium on Foundations of Computer Science ({FOCS} 2026)}, 2026.
\newblock arXiv:2608.19158.

\bibitem[Bha25]{Bha25}
Sreejata~Kishor Bhattacharya.
\newblock Random restrictions of bounded low degree polynomials are juntas.
\newblock In {\em 16th Innovations in Theoretical Computer Science Conference (ITCS 2025)}, pages 17:1--17:21, 2025.

\bibitem[BLM13]{Lugosi}
St{\'e}phane Boucheron, G{\'a}bor Lugosi, and Pascal Massart.
\newblock {\em Concentration Inequalities: A Nonasymptotic Theory of Independence}.
\newblock Oxford University Press, Oxford, 2013.

\bibitem[BSdW22]{BSdW22}
Nikhil Bansal, Makrand Sinha, and Ronald de~Wolf.
\newblock Influence in completely bounded block-multilinear forms and classical simulation of quantum algorithms.
\newblock In {\em 37th Computational Complexity Conference (CCC 2022)}, pages 28:1--28:21, 2022.

\bibitem[DFKO07]{DFKO07}
Irit Dinur, Ehud Friedgut, Guy Kindler, and Ryan O'Donnell.
\newblock On the {F}ourier tails of bounded functions over the discrete cube.
\newblock {\em Israel Journal of Mathematics}, 160:389--412, 2007.

\bibitem[DMP19]{DMP19}
Andreas Defant, Mieczys{\l}aw Masty{\l}o, and Antonio P{\'e}rez.
\newblock On the {F}ourier spectrum of functions on {B}oolean cubes.
\newblock {\em Mathematische Annalen}, 374(1):653--680, 2019.

\bibitem[DP09]{DubhashiPanconesi09}
Devdatt~P. Dubhashi and Alessandro Panconesi.
\newblock {\em Concentration of Measure for the Analysis of Randomized Algorithms}.
\newblock Cambridge University Press, Cambridge, 2009.

\bibitem[EG24]{Esc24}
Francisco Escudero~Guti{\'e}rrez.
\newblock Influences of {F}ourier completely bounded polynomials and classical simulation of quantum algorithms.
\newblock {\em Chicago Journal of Theoretical Computer Science}, 2024(2), 2024.

\bibitem[EGSP26]{ESP26}
Francisco Escudero~Guti{\'e}rrez, Miquel Saucedo, and Carlos Palazuelos.
\newblock Optimal inequalities for completely bounded polynomials and the limitations of quantum query algorithms, 2026.
\newblock arXiv:2609.05201.

\bibitem[GLLZ21]{Liu}
Siyao Guo, Qian Li, Qipeng Liu, and Jiapeng Zhang.
\newblock Unifying presampling via concentration bounds.
\newblock In Kobbi Nissim and Brent Waters, editors, {\em Theory of Cryptography -- 19th International Conference, {TCC} 2021, Part {I}}, volume 13042 of {\em Lecture Notes in Computer Science}, pages 177--208, Cham, 2021. Springer.

\bibitem[GM83]{GM83}
Mikhail Gromov and Vitali~D. Milman.
\newblock A topological application of the isoperimetric inequality.
\newblock {\em American Journal of Mathematics}, 105:843--854, 1983.

\bibitem[GMNR26]{GMNR26}
Uma Girish, Kunal Mittal, Barak Nehoran, and Ran Raz.
\newblock Distributional variants of the {A}aronson--{A}mbainis conjecture, 2026.
\newblock arXiv:2609.35327.

\bibitem[HMP26]{HMP26}
Thomas Huffstutler, David Miloschewsky, and Supartha Podder.
\newblock A short proof of the {A}aronson-{A}mbainis conjecture via the completion framework.
\newblock arXiv:2611.12795, 2026.

\bibitem[LM26]{LM26}
Qipeng Liu and Saachi Mutreja.
\newblock Parallel quantum advantage with limited adaptivity requires structure, 2026.
\newblock arXiv:2608.20297.

\bibitem[LZ23]{LZ22}
Shachar Lovett and Jiapeng Zhang.
\newblock Fractional certificates for bounded functions.
\newblock In {\em 14th Innovations in Theoretical Computer Science Conference ({ITCS} 2023)}, volume 251 of {\em LIPIcs}, pages 84:1--84:13. Schloss Dagstuhl -- Leibniz-Zentrum f{\"u}r Informatik, 2023.

\bibitem[Mar96]{Marton96}
Katalin Marton.
\newblock A measure concentration inequality for contracting {M}arkov chains.
\newblock {\em Geometric and Functional Analysis}, 6(3):556--571, 1996.

\bibitem[Mid04]{Mid04}
Gatis Midrij{\=a}nis.
\newblock Exact quantum query complexity for total {B}oolean functions, 2004.
\newblock arXiv:quant-ph/0403168.

\bibitem[Mon12]{Mon12}
Ashley Montanaro.
\newblock Some applications of hypercontractive inequalities in quantum information theory.
\newblock {\em Journal of Mathematical Physics}, 53(12):122206, 2012.

\bibitem[MR02]{MolloyReed02}
Michael Molloy and Bruce Reed.
\newblock {\em Graph Colouring and the Probabilistic Method}, volume~23 of {\em Algorithms and Combinatorics}.
\newblock Springer, Berlin, Heidelberg, 2002.

\bibitem[Nis91]{Nis91}
Noam Nisan.
\newblock {CREW} {PRAM}s and decision trees.
\newblock {\em SIAM Journal on Computing}, 20(6):999--1007, 1991.

\bibitem[NS94]{NS94}
Noam Nisan and Mario Szegedy.
\newblock On the degree of {B}oolean functions as real polynomials.
\newblock {\em Computational Complexity}, 4(4):301--313, 1994.

\bibitem[OZ16]{OZ16}
Ryan O'Donnell and Yu~Zhao.
\newblock Polynomial bounds for decoupling, with applications.
\newblock In {\em 31st Conference on Computational Complexity (CCC 2016)}, pages 24:1--24:18, 2016.

\bibitem[Rei00]{Rei}
David Reimer.
\newblock Proof of the van den {B}erg--{K}esten conjecture.
\newblock {\em Combinatorics, Probability and Computing}, 9(1):27--32, 2000.

\bibitem[{Sim}26]{TCSAI}
{Simons Institute for the Theory of Computing}.
\newblock {AI + TCS Working Group Report}.
\newblock Working group report, 2026.

\bibitem[Ste97]{Steele97}
J.~Michael Steele.
\newblock {\em Probability Theory and Combinatorial Optimization}, volume~69 of {\em CBMS-NSF Regional Conference Series in Applied Mathematics}.
\newblock Society for Industrial and Applied Mathematics, Philadelphia, PA, 1997.

\bibitem[Tal95]{Talagrand95}
Michel Talagrand.
\newblock Concentration of measure and isoperimetric inequalities in product spaces.
\newblock {\em Publications Math{\'e}matiques de l'IH{\'E}S}, 81:73--205, 1995.

\bibitem[Tal13]{Tal13}
Avishay Tal.
\newblock Properties and applications of {B}oolean function composition.
\newblock In {\em Proceedings of the 4th Conference on Innovations in Theoretical Computer Science ({ITCS} '13)}, pages 441--454. ACM, 2013.

\bibitem[Tur26]{Tur}
David Turturean.
\newblock A proof of the {A}aronson-{A}mbainis conjecture.
\newblock arXiv:2611.09773, 2026.

\end{thebibliography}
}

\appendix
\crefalias{section}{appendix}

\section{Optimality of the Tail Bound}\label{sec:optimality}

\paragraph{The Two-Sided Condition is Necessary.} Partition $[n]$ into blocks of size $\log_2 n$ and let $f(x)=1$ if $x$ is all-ones on some block and $f(x)=0$ otherwise. Then $\frac1{2\log_2n}\le\Pr[f(\bX)=1]\le\frac1{\log_2n}$, so $\mathrm{med}(f)=0$. If $f(x)=1$, let $\theta(x)$ be the indicator vector of an all-ones block of $x$. Otherwise let $\theta(x)=0$. These certificates satisfy the one-sided condition \cref{eq:onesided-Tal} with $K=\log_2n$ and $\E\theta_i(\bX)\le1/n$, so $V(\frac12)\le2\log_2n/n$. So \cref{thm:tail} cannot hold with one-sided certificates, since it would give $\Pr[f(\bX)=1]\le\exp(-c\,n/\log_2 n)$, while $\Pr[f(\bX)=1]\ge1/(2\log_2 n)$. With two-sided certificates, if $f(x)=0$, then setting any block of $x$ to all ones changes $f$, so $\theta(x)$ needs weight at least $1$ on every block and $\|\theta(x)\|_1\ge n/\log_2 n$.

\paragraph{The Factor $K/t$ is Necessary and Optimal.}

We construct a function $f$ with certificates $\theta$ satisfying \eqref{eq:twosided-Tal} with $K=2$ such that at $t=n^{-1/3}/32$, we have
\[
\Pr\bigl[|f(\bX)-\mathrm{med}(f)|\ge t\bigr]=e^{-\Theta(n^{1/3})},
\]
while $\|\E[\theta(\bX)]\|_2^2=O(n^{-4/3})$ and $V(t)=O(n^{-1})$. Then $t^2/V(t)=\Omega(n^{1/3})$, so the bound of \cref{thm:tail} gives the true tail. Without the factor $K/t$, the bound would be $2\exp(-c\,t^2/\|\E[\theta(\bX)]\|_2^2)=e^{-\Omega(n^{2/3})}$, which is too good to be true.\\

\noindent\underline{\emph{The function.}} We build $f$ from \emph{addressed AND} functions. Let $m=\frac13\log_2n$ and take a complete binary tree with $m$ levels in which every node $v$ has a stop coordinate $s_v$ and a direction coordinate $d_v$. The direction coordinates pick a root-to-leaf path: start at the root and at each node $v$ move to the child given by $d_v$. The addressed AND $A(x)$ is $1$ if all stop coordinates on this path are $1$ and $0$ otherwise. A decision tree computes $A$ by walking down this path. At each node $v$ it queries $s_v$ and rejects if $s_v=-1$. Otherwise, it accepts if $v$ is a leaf and else queries $d_v$ and moves to that child. So, $A(x)=1$ with probability $n^{-1/3}$ and the tree makes fewer than $\log_2n$ queries.

We take $N=n^{2/3}/2$ addressed ANDs $A_1,\dots,A_N$ on disjoint coordinates, each computed by its own tree. Let $W(x)=\sum_jA_j(x)$ be the number of trees that accept $x$ and $L(x)\ge N$ be the total number of queries they make on $x$ and $r=n^{1/3}/4=\frac12\E[W(\bX)]$. We set
\[
f(x)=\frac{(r-W(x))_+}{L(x)},
\]
so $f(x)>0$ only when fewer than $r$ trees accept $x$. Dividing by $L(x)$ keeps the certificates cheap.\\

\noindent\underline{\emph{The tail.}} By the Chernoff bound, $\Pr[f(\bX)>0]=\Pr[W(\bX)<r]\le e^{-n^{1/3}/16}$, so $\mathrm{med}(f)=0$. Conversely, with probability $(1-n^{-1/3})^N \ge e^{-n^{1/3}}$, no tree accepts. Conditioned on this, each tree makes at most $8$ queries in expectation, so by Markov's inequality $L(\bX)\le8n^{2/3}$ with probability at least $\frac12$, in which case $f(\bX)=r/L(\bX)\ge t$. Hence $\Pr[f(\bX)\ge t]=e^{-\Theta(n^{1/3})}$.\\

\noindent\underline{\emph{The certificates.}} Since $f(x)$ is determined by the coordinates queried on $x$, $\theta(x)$ puts weight only on these. If $W(x)<r$, each gets weight $2/L(x)$. Otherwise $f(x)=0$, and only the coordinates queried by trees that accept $x$ get weight, each $n^{-1/3}/(2W(x))$. In both cases $\|\theta(x)\|_1\le2$.

To check \eqref{eq:twosided-Tal} at $x$ and $y$, let $a$ be the number of trees that, on input $x$, query a coordinate where $x$ and $y$ differ. The other trees behave the same on $y$, so $|W(x)-W(y)|\le a$ and $|L(x)-L(y)|\le a\log_2n$. If $W(x)<r$, the coordinates where $x$ and $y$ differ carry weight at least $2a/L(x)$. This is at least $|f(x)-f(y)|$, since $L(x)|f(x)-f(y)|\le a+f(y)a\log_2n\le2a$ as $f(y)\le r/N\le1/\log_2n$. If $W(x)\ge r>W(y)$, then $|f(x)-f(y)|=f(y)\le(r-W(y))/N$. At least $W(x)-W(y)$ trees that accept $x$ query such a coordinate, so these coordinates carry weight at least
\[
\frac{n^{-1/3}}2\cdot\frac{W(x)-W(y)}{W(x)}\ge\frac{n^{-1/3}}2\cdot\frac{r-W(y)}r=\frac{r-W(y)}N.
\]
If $W(x),W(y)\ge r$, then $f(x)=f(y)=0$.\\

\noindent\underline{\emph{The averaged certificates.}} Unless $W(\bX)<r$, a coordinate gets weight at most $n^{-1/3}/(2r)=2n^{-2/3}$ and only if an accepting tree queries it. For a coordinate at a node with depth $j$, this happens with probability $2^{-j}n^{-1/3}$. Since $\theta_i\le2$ and $\Pr[W(\bX)<r]\le e^{-n^{1/3}/16}$, we get $\E[\theta_i(\bX)]\le2^{1-j}n^{-1}+2e^{-n^{1/3}/16}$. Summing over the $2^jn^{2/3}$ coordinates on each level $j$ gives $\|\E[\theta(\bX)]\|_2^2=O(n^{-4/3})$.

\section{Proof of Coupling with Frozen Coordinates}\label{sec:frozen}

To prove \cref{lem:frozen}, we require the following quantitative variant of the Butterfly inequality of Reimer~\cite{Rei}. This was discovered as a part of the LLM-developed proof~\cite{Tur} of the Aaronson-Ambainis conjecture. 

\begin{theorem}[Quantitative Butterfly lemma]\label{thm:butterfly}
Let $A\subseteq \pmones$ and $D\subseteq[n]$ and give each $x\in A$ a set $R_x\subseteq D$ with $\face{x}{R_x}\subseteq A$. Then, there is a permutation $\tau$ of $A$ that changes only coordinates in $D$, such that
\begin{enumerate}[label=(\roman*)]
\item $\tau_i(x)=-x_i$ for every $x\in A$ and every $i\in R_x$.
\item $|\{x\in A\mid\tau_i(x)=x_i\}|\le|\partial_iA|$ for every $i\in D$.
\end{enumerate}
\end{theorem}

\Cref{thm:butterfly} has a short, one-page proof using the polynomial method. We refer to~\cite{AAexposition} for a detailed exposition. Here, we use \Cref{thm:butterfly} to prove \cref{lem:frozen}. The idea is that a point of $A$ and a uniform point of the cube are opposite corners of the subcube on the coordinates where they differ, so \cref{lem:frozen} is \cref{thm:butterfly} applied in that subcube. Choosing the point of $A$ among those that can flip the frozen coordinates without leaving $A$ ensures that the frozen coordinates do not flip.

\begin{proofof}{\cref{lem:frozen}} We describe the construction of the coupling and its three properties in order.\\

\noindent\underline{\emph{Coupling.}} \cref{thm:butterfly} gives a permutation of $A$, while we need a coupling of the uniform distribution on the whole cube with a point of $A$. So we will start from a uniform point $\bY$ of the cube, pick a helper point $\bX$ of $A$ that can flip its coordinates in $H(\bY)$ without leaving $A$ and let $\bY'$ be the image of $\bX$ under a permutation $\tau_{\bD}$ of $A$ that changes only the coordinates $\bD$ where $\bX$ and $\bY$ differ. Then $\bY'$ will agree with $\bY$ outside $\bD$ and we will choose $\tau_{\bD}$ so that $\bY'$ also agrees with $\bY$ on the frozen coordinates $H(\bY)$.

For each $D\subseteq[n]$, apply \cref{thm:butterfly} with this $D$ and the sets $R_x=H(x^{(D)})\cap D$ if
$x\in\intr_{H(x^{(D)})}(A)$ and $R_x=\emptyset$ otherwise. These sets satisfy
$\face{x}{R_x}\subseteq A$, that is, the red wing of the butterfly in
\cref{fig:butterfly} lies in $A$, since $x\in A$ when $R_x=\emptyset$ and since $R_x\subseteq H(x^{(D)})$ and $x\in\intr_{H(x^{(D)})}(A)$ otherwise. Let $\tau_D$ be the resulting permutation of $A$.

Now let $\bY$ be uniform on $\pmones$. Given $\bY=y$, let $\bX$ be uniform on $\intr_{H(y)}(A)$, which is nonempty since it has measure at least $\gamma$. Let $\bD$  be the set of coordinates where $\bX$ and $y$ differ, so that $\bY=\bX^{(\bD)}$, and let $\bY'=\tau_{\bD}(\bX)\in A$. Since $\tau_{\bD}$ changes only coordinates in $\bD$, the random variable $\bY'$ agrees with $\bY$ outside $\bD$. For $i\in \bD$, we have that $\bY'_i=\bY_i$ exactly when $\bY'_i\ne \bX_i$.\\

\begin{figure}[ht]
\centering
\begin{tikzpicture}[scale=0.9,
  pt/.style={circle,draw,fill=white,inner sep=1.6pt},
  body/.style={circle,fill=black!80,inner sep=2pt},
  num/.style={circle,draw,fill=white,inner sep=1pt,font=\scriptsize}]
\fill[gray!12] plot[smooth cycle, tension=0.65] coordinates {(-1.2,0.7) (-0.4,2.25) (1.65,3.15) (4.15,3.15) (6.9,1.95) (7.0,0.7) (5.3,-0.2) (3.25,-1.05) (1.65,-1.75) (-0.4,-0.85)};
\fill[red!70,opacity=0.85] (0.0,0.0) -- (1.8,1.6) -- (3.6,0.0) -- (1.8,-1.55) -- cycle;
\fill[orange!55!yellow,opacity=0.9] (3.6,0.0) -- (5.4,1.6) -- (7.2,0.0) -- (5.4,-1.6) -- cycle;
\draw[dashed,gray!60!black] plot[smooth cycle, tension=0.65] coordinates {(-1.2,0.7) (-0.4,2.25) (1.65,3.15) (4.15,3.15) (6.9,1.95) (7.0,0.7) (5.3,-0.2) (3.25,-1.05) (1.65,-1.75) (-0.4,-0.85)};
\draw[line width=1.8pt,dash pattern=on 5pt off 3pt,black!85] (5.4,1.6) -- (7.2,0.0);
\draw[very thick,-{Stealth}] (0.15,0.0) -- (3.45,0.0);
\draw[very thick,-{Stealth}] (3.75,0.1) -- (5.25,1.5);
\node[pt] at (0.0,0.0) {};
\node[body] at (3.6,0.0) {};
\node[pt] at (5.4,1.6) {};
\node[pt] at (7.2,0.0) {};
\node[num] at (1.8,0.35) {1};
\node[num] at (4.75,0.45) {2};
\node at (-0.35,0.0) {$\bX$};
\node at (8.25,0.0) {$\bY=\bX^{(\bD)}$};
\node at (5.4,2.0) {$\bY'=\tau_{\bD}(\bX)$};
\node at (3.5,0.55) {$\bX^{(\bR)}$};
\node at (0.0,2.1) {$A$};
\end{tikzpicture}
\caption{The proof of \cref{lem:frozen} in the subcube on $\bD$, with $\bR=\bR_{\bX}=H(\bY)\cap {\bD}$. The
red wing $\face{\bX}{\bR}$ lies in $A$ and the yellow wing consists of the points that agree with
$\bY$ on $\bR$. The permutation $\tau_{\bD}$ moves $\bX$ across the red wing to the body $\bX^{(\bR)}$ via
\stepnum{1} and then along the yellow wing toward $\bY$ inside $A$ via \stepnum{2}, leaving
the dashed coordinates unflipped.}
\label{fig:butterfly}
\end{figure}

\noindent \underline{\emph{Properties.}} Property (i) says that $\bY'$ does not change the frozen coordinates of $\bY$. Since $\bX\in\intr_{H(\bY)}(A)$ and $\bX^{(\bD)}=\bY$, we have $\bR_{\bX}=H(\bY)\cap \bD$, so by property~(i) of \cref{thm:butterfly},
$\bY'_i=-\bX_i=\bY_i$ for every $i\in \bR_{\bX}$. That is, $\tau_{\bD}$ flips all of $\bR_{\bX}$, crossing the red
wing via leg \stepnum{1} in \cref{fig:butterfly}, so $\bY'$ lies in the yellow wing. As $\bY'$
also agrees with $\bY$ outside $\bD$, it agrees with $\bY$ on all of $H(\bY)$.

For properties (ii) and (iii), we count. The pair $(\bX,\bD)$ equals $(x,D)$ only if $\bY=x^{(D)}$ and then $\bX=x$. Since $\intr_{H(y)}(A)$ has at least $\gamma2^n$ points, this has probability at most $2^{-n}\cdot\frac1{\gamma2^n}=\frac1{\gamma4^n}$ for every $x\in A$ and $D\subseteq[n]$.

Property (ii) says that $\bY'$ does not land on any point much more often than a uniform point would. Fix $z\in\pmones$. For each $D$ there is at most one $x\in A$ with $\tau_D(x)=z$ since $\tau_D$ is a permutation of $A$, so $\bY'=z$ only if $(\bX,\bD)$ is one of these pairs. Summing over the $2^n$ subsets $D \subseteq [n]$ gives $\Pr[\bY'=z]\le\frac{2^n}{\gamma4^n}=\frac{2^{-n}}\gamma$, which is the second property.

Property (iii) says that the coupling rarely changes coordinate $i$ of $\bY$. A change
in coordinate $i$ can only happen when $i\in \bD$, since otherwise $\bY'_i=\bX_i=\bY_i$, because
$\tau_{\bD}$ changes only coordinates in $\bD$. When $i\in \bD$, we have $\bY_i=-\bX_i$, so
$\bY'_i\ne \bY_i$ means that $\tau_{\bD}$ failed to flip coordinate $i$ of $\bX$. In
\cref{fig:butterfly}, this means that leg \stepnum{2}, which runs along the yellow wing
toward $\bY$, stops short of $\bY$ in direction $i$, as shown by the dashed segment. By property~(ii) of \cref{thm:butterfly}, for each of the $2^{n-1}$ sets $D$ that contain $i$, $\tau_D$ fails to flip coordinate $i$ at no more than $|\partial_iA|=\frac12\Inf_i(A)2^n$ points of $A$. Hence, 
\begin{align*}
\Pr[\bY'_i\ne\bY_i]&\le\sum_{D\ni i}\ \sum_{\substack{x\in A\\ \tau_D(x)_i=x_i}}\Pr[(\bX,\bD)=(x,D)]\\
&\le2^{n-1}\cdot\tfrac12\Inf_i(A)2^n\cdot\frac1{\gamma4^n}=\frac{\Inf_i(A)}{4\gamma},
\end{align*}
which is the third property. \qedhere
\end{proofof}

\end{document}